\documentclass[pdflatex,sn-nature]{sn-jnl}

\usepackage{graphicx}
\usepackage{amsmath}
\usepackage{xcolor}
\usepackage{textcomp}
\usepackage{manyfoot}
\usepackage{lmodern}
\usepackage{pifont}

\graphicspath{{../main_figures/}{../extended_figures/}}
\DeclareMathOperator{\sign}{sign}

\makeatletter
\renewcommand{\fnum@figure}{\textbf{\figurename~\thefigure~\textbar}}
\newcommand{\authormark}[1]{\g@addto@macro\artauthors{\textsuperscript{#1}}}
\newcommand{\correspondence}[1]{\g@addto@macro\auaddress{\vskip24pt#1\par\vskip24pt}}
\renewcommand{\email}[1]{\textcolor{blue}{#1}}
\g@addto@macro\abstractfont{\unboldmath}
\def\NAT@sep{,}
\makeatother

\begin{document}

\title{Spectrally multiplexed and scalable sources of pure single photons in thin-film lithium niobate}

\author[1]{\fnm{Jiayu} \sur{Yang}}\authormark{*}
\author[1]{\fnm{C. J.} \sur{Xin}}\authormark{\dag}
\author[1]{\fnm{Donald} \sur{Witt}}
\author[1]{\fnm{Tong} \sur{Ge}}
\author[1]{\fnm{Matthew} \sur{Yeh}}\authormark{\S}
\author[1]{\fnm{Shengyuan} \sur{Lu}}
\author[1,2]{\fnm{Nicholas} \sur{Townsend}}
\author[1]{\fnm{Chang} \sur{Jin}}
\author[1,3]{\fnm{Yunxiang} \sur{Song}}
\author[1]{\fnm{Letícia S.} \sur{Magalhães}}
\author[1]{\fnm{Andrea} \sur{Cordaro}}
\author[1]{\fnm{Xinrui} \sur{Zhu}}
\author[4]{\fnm{Jack H.} \sur{Lichtman}}
\author[5]{\fnm{Arthur} \sur{McClelland}}
\author[1]{\fnm{Amirhassan} \sur{Shams-Ansari}}\authormark{\ddag}
\author[4]{\fnm{Michael G.} \sur{Raymer}}
\author[4]{\fnm{Brian J.} \sur{Smith}}
\author[1]{\fnm{Neil} \sur{Sinclair}}
\author[1]{\fnm{Marko} \sur{Lončar}}\authormark{**}

\affil[1]{John A. Paulson School of Engineering and Applied Sciences, Harvard University, Cambridge, MA 02138, USA}
\affil[2]{Department of Electrical and Computer Engineering, Brigham Young University, Provo, UT 84602, USA}
\affil[3]{Quantum Science and Engineering, Harvard University, Cambridge, MA 02138, USA}
\affil[4]{Department of Physics and Oregon Center for Optical, Molecular and Quantum Science, University of Oregon, Eugene, OR 97403, USA}
\affil[5]{Center for Nanoscale Systems, Harvard University, Cambridge, MA 02138, USA}
\affil[\dag]{Present address: HyperLight Corporation, 675 Massachusetts Ave, Cambridge, MA 02139, USA}
\affil[\S]{Present address: Center for Quantum Information Processing, Department of Physics, New York University, New York, NY 10003, USA}
\affil[\ddag]{Present address: Monarch Quantum, 10150 Meanley Drive, San Diego, CA 92131, USA}
\correspondence{*\email{jiayuyang@g.harvard.edu}; **\email{loncar@g.harvard.edu}}

\abstract{Pure and indistinguishable single photons are essential for optical quantum communication, computing, and networking\cite{knill2001,kimble2008,alexander2025,chen2023}.
Spontaneous photon-pair generation offers a versatile route to heralded single photons\cite{caspani2017,meyer-scott2020}, but spectral correlations, multiphoton emission and limited scalability\cite{graffitti2018a,christ2012} have hindered its use in large-scale quantum systems.
Here we demonstrate high-purity and spectrally multiplexed heralded single-photon sources on a wafer-scale thin-film lithium niobate (TFLN) platform, at telecommunication wavelengths.
Up to four spectral channels are realized by combining ferroelectric domain engineering with integrated polarization beam splitter-rotators for efficient photon separation and photonic wire bonds for robust optical interfacing.
Our sources exhibit a state-of-the-art heralded second-order correlation of $g_h^{(2)}(0)=3.6\times10^{-4}$ and a large coincidence-to-accidental ratio of 9290, while maintaining an on-chip aggregated pair generation rate of 39.6 kHz across four spectral channels under low pump power, thus revealing the multiplexing advantage.
Unheralded second-order correlations indicate a high spectral purity of 99.0\%, while heralded photons from independently fabricated chips are highly indistinguishable with Hong-Ou-Mandel interference visibility of 84.4\%.
By uniting high-purity photon generation, spectral multiplexing and chip-to-chip reproducibility on a TFLN platform capable of spectral, temporal and polarization control of light, this work enables widespread application of photonic quantum information technologies.}

\maketitle

\section{Introduction}

Indistinguishable single photons with high purity are a central resource for photonic quantum computing\cite{knill2001,alexander2025}, networking\cite{kimble2008}, and metrology\cite{slussarenko2017}.
The main approaches to generating single photons rely on either individual quantum emitters, such as atoms, ions, molecules, quantum dots, and color centers\cite{aharonovich2016,senellart2017,main2025}, or spontaneous nonlinear processes\cite{caspani2017,meyer-scott2020,hong1986} that generate photon pairs.
Although quantum emitters can provide on-demand single-photon emission, their implementation suffers from practical challenges.
For example, trapped-atom and trapped-ion sources require complex experimental apparatuses, and have limited collection efficiency\cite{schupp2021,thomas2022}.
Quantum dots, color centers in diamond, and molecules offer promising routes to on-demand single-photon generation, but scaling these sources requires precise alignment with photonic structures for efficient collection, individual spectral tuning to overcome inhomogeneous broadening, and often cryogenic operation to mitigate environment-induced decoherence and preserve photon indistinguishability\cite{aharonovich2016,senellart2017,zhai2022}.
On the other hand, nonlinear processes like spontaneous parametric down-conversion (SPDC) and spontaneous four-wave mixing in materials with second- and third-order optical nonlinearity, respectively, offer room-temperature operation, tunable emission wavelengths and bandwidths, as well as integration with photonic circuits\cite{caspani2017,meyer-scott2020,paesani2020,wang2020,spring2017}.
Although they produce photon pairs probabilistically, heralding of one photon by detecting the other realizes heralded single-photon sources (HSPSs).

An ideal HSPS would combine high single-photon rates and heralding efficiency with high spectral and photon-number purity, and indistinguishability between independently generated photons.
Photons from such sources produce high interference visibility and therefore feature high fidelity for all quantum operations without compromising rates.
However, current SPDC-based HSPSs suffer from spectral correlation, multiphoton emission, and distinguishability between devices\cite{meyer-scott2020,graffitti2018a,christ2012,vandekerckhove2026}.
For example, material dispersion results in strong spectral correlations between generated photon pairs, while finite device lengths result in sinc-profiled phase-matching functions (PMFs) whose sidelobes produce additional spectral correlations.
Both effects limit the spectral purity for the heralded single-photon state\cite{grice2001,mosley2008,branczyk2011,graffitti2018a}.
At the same time, current implementations suffer from a trade-off between pair generation rate (PGR) and photon-number purity\cite{christ2012,meyer-scott2020}.
One promising approach to address this is based on multiplexing, where PGR is distributed across multiple channels, each operating at a low mean photon number\cite{collins2013,xiong2016,kaneda2019}.
However, most commonly used approaches based on spatial and temporal multiplexing suffer from increased photonic circuit complexity or additional loss\cite{meyer-scott2020,chen2023}.
Finally, integrated photonic approaches to HSPS, and especially those based on second-order nonlinear ($\chi^{(2)}$) processes, are highly sensitive to material and fabrication imperfections\cite{vandekerckhove2026,xin2025,santandrea2019}.
This makes it challenging to realize $\chi^{(2)}$-based indistinguishable sources in a scalable fashion.

Here, we realize integrated spectrally multiplexed\cite{joshi2018,grimaupuigibert2017,hiemstra2020,yu2022a,xu2022a} photon-pair sources that overcome all of the aforementioned limitations.
To achieve this, we harness the unique properties of the integrated thin-film lithium niobate (TFLN) photonic platform\cite{zhu2021,maeder2026,zhao2020,boes2023,hu2025a}: strong second-order nonlinearity that can be engineered by ferroelectric domain inversion (periodic poling)\cite{zhao2020,xue2021,mckenna2022a}, tight optical confinement that enables strong interaction between optical fields and allows for dispersion engineering\cite{xin2022,wang2026a,kuttner2026,jankowski2020}, and wafer-scale fabrication which allows the sources to be produced at scale.
Furthermore, its strong Pockels effect in principle allows integration of electro-optic devices on the same chip, to perform temporal, spectral and spatial control of emitted photons\cite{zhu2021,hu2025a,ekici2025}.

Here, building on pioneering work by Fedrizzi and co-workers\cite{morrison2022}, we realize dispersion-engineered sources using customized domain inversion patterns for phase matching.
Using a spectrally shaped pulsed pump, we achieve HSPSs with Gaussian lineshape of emitted photons at the telecommunication band, featuring near-unity spectral purity and spectral multiplexing.
Our spectrally multiplexed source consists of up to four spectrally separable channels, aligned with commercial off-chip coarse wavelength-division-multiplexing (CWDM) grid.
To overcome the sensitivity of the PMF to waveguide-geometry and wafer thickness variations and thus improve the indistinguishability between different sources, we combine adapted poling\cite{chen2024}, calibrated pole-after-etch\cite{xin2025}, and sidewall poling\cite{franken2026} techniques.
After the poling section, an integrated polarization beam splitter-rotator (PBSR) is used to separate the orthogonally polarized signal and idler beams and convert them to the same polarization.
Finally, photonic wire bonding is used to permanently attach an optical fiber array\cite{lindenmann2012} (Fig. 1a).
As a result of these advances, our integrated sources achieve high spectral purity (P = 99.0\%), record-low heralded second-order correlation ($g_h^{(2)}(0)=(3.6\pm0.9)\times10^{-4}$), and a high coincidence-to-accidental ratio (CAR = 9290) while maintaining a large PGR (39.6 kHz aggregated over 4 channels).
We also show four-fold Hong-Ou-Mandel (HOM) interference visibility of (88.3 $\pm$ 1.5)\%, indicating the high purity of the heralded single photon in a single device.
We confirm the scalability of our wafer-scale fabrication approach for producing indistinguishable photon-pair sources by demonstrating a HOM interference visibility of (84.4 $\pm$ 0.7)\% between photons originating from different chips.
These results bring together spectral multiplexing, high spectral and photon-number purity, and quantum interference between independent chips in a single active integrated photonic platform.
By increasing the available heralded single-photon rate while enabling interference between separately fabricated sources, this work significantly advances the status quo of integrated HSPSs, thereby providing a foundation for larger photonic quantum computing and networking experiments.

\begin{figure}[tbp]
\centering
\includegraphics[width=\textwidth]{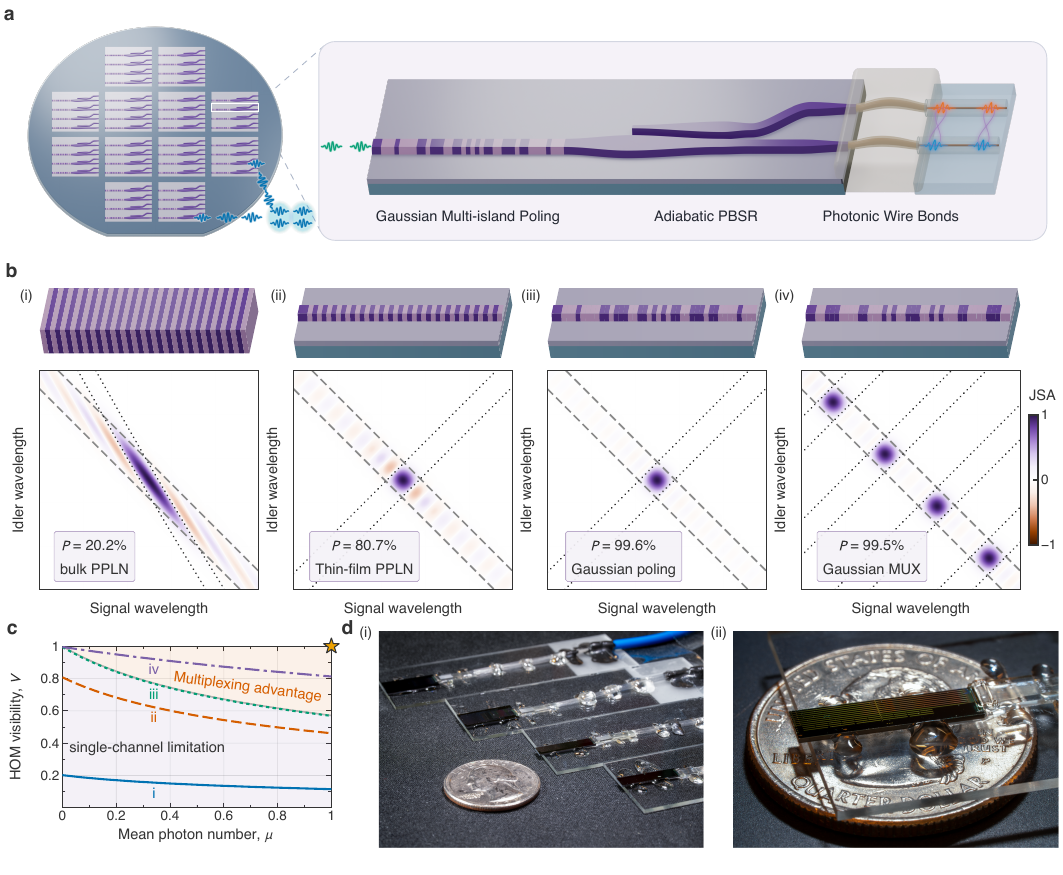}
\caption{\textbf{Integrated spectrally multiplexed heralded single-photon sources in thin-film lithium niobate.} \textbf{a}, Schematic layout of the wafer-scale heralded single-photon sources.
The expanded view shows an individual device combining Gaussian multi-island poling, an adiabatic polarization beam splitter-rotator (PBSR), and photonic wire bonds connecting fiber arrays.
\textbf{b}, Poling scheme and simulated joint spectral amplitude for \textbf{(i)} bulk periodically poled lithium niobate (PPLN), \textbf{(ii)} a dispersion-engineered waveguide with periodic poling, \textbf{(iii)} a dispersion-engineered waveguide with Gaussian phase matching, and \textbf{(iv)} a single waveguide with four Gaussian phase-matching islands.
The values of $P$ indicate simulated spectral purities; the dotted lines are the phase-matching functions, and the dashed lines are the pump envelope functions.
For \textbf{(iv)}, $P$ quantifies the average purity of a single island.
\textbf{c}, Calculated Hong-Ou-Mandel visibility $V$ versus mean photon number per pulse, $\mu$, for schemes (i)--(iv) in b.
The star represents an ideal deterministic source schematically.
The shaded regions illustrate the single-channel limitation (purple) and the proposed multiplexing advantage (orange).
\textbf{d}, Photographs of \textbf{(i)} four packaged chips from one wafer and \textbf{(ii)} a close-up of a chip with 8 packaged devices, shown with a U.S. quarter for scale.}
\label{fig:1}
\end{figure}

\section{Results}

\subsection{Design and fabrication}

When a pulsed pump is coupled into the phase-matched region of our HSPS, a pair of photons can be generated via SPDC\cite{hong1986,zhao2020} (Fig. 1a).
The two-photon component of the state can be described as $|\psi\rangle=\iint d\omega_s\,d\omega_i\,f(\omega_s,\omega_i)\,|\omega_s,\omega_i\rangle$, where $f(\omega_s,\omega_i)=\alpha(\omega_p)\,\varphi(\Delta k)$ is joint spectral amplitude (JSA)\cite{grice2001}, $\alpha(\omega_p)$ is the pump envelope function (PEF), and $\varphi(\Delta k)$ is PMF.
The frequencies of the signal ($\omega_s$), idler ($\omega_i$) and pump ($\omega_p$) are constrained by energy conservation ($\omega_p=\omega_s+\omega_i$).
As a result, while the lineshape and bandwidth of PEF can be engineered by pulse shaping of the pump beam\cite{faleo2026}, its slope, $d\omega_i/d\omega_s$, is always negative in the signal--idler frequency space (Fig. 1b, grey dashed lines).
$\Delta k(\omega_s,\omega_i)=k(\omega_p)-k(\omega_s)-k(\omega_i)$ ($k(\omega_j)=n(\omega_j)\omega_j/c,\ j\in\{p,i,s\}$) is the momentum mismatch between the three waves, due to dispersion.
In ferroelectric materials like TFLN, quasi-phase matching is often used to compensate for $\Delta k$ and thus allow for the efficiency of the photon-pair generation to increase linearly with the device length.
Specifically, the PMF is engineered by controlling ferroelectric domain orientation along the propagation direction according to $\varphi[\Delta k(\omega_s,\omega_i)]=\mathcal{F}[g(z)]$, where the right-hand side represents the Fourier transform of the nonlinearity along the device after poling.
For example, in conventional periodically poled waveguides $g(z)$ is a finite-length periodic square function, giving rise to PMFs with sinc profiles.
The slope of the PMF in signal--idler frequency space is set by the group indices\cite{grice2001,xin2022} of signal ($n_{g,s}$), idler ($n_{g,i}$) and pump ($n_{g,p}$), so that $\frac{d\omega_i}{d\omega_s}=(n_{g,s}-n_{g,p})/(n_{g,p}-n_{g,i})$.
    
Importantly, in both bulk lithium niobate (LN) and conventional low-index-contrast LN waveguides formed by proton exchange or ion indiffusion\cite{montaut2017,alibart2016}, PMFs of SPDC processes exhibit negative slope (Fig. 1b(i)), dominated by LN's material dispersion.
Therefore, the slopes of the PMF and PEF are similar, and the resulting JSA is an elongated elliptical region with strong frequency correlations.
This leads to low spectral purity for signal photons after heralding, resulting in low interference visibility\cite{mosley2008,grice2001}.
In high-index-contrast TFLN waveguides, however, geometric dispersion can be used to overcome limitations of normal material dispersion giving rise to positive slope of PMF\cite{xin2022}.
Matching the PEF and PMF bandwidths reduces correlations in the central spectral lobe, but sinc sidelobes still limit purity (Fig. 1b(ii)).
To suppress the sidelobes, customized poling is used instead of periodic poling, resulting in a near-Gaussian PMF\cite{branczyk2011,xin2022,wang2026a,kuttner2026,morrison2022,dixon2013,graffitti2018}, as shown in Fig. 1b(iii).
In this work, we develop more complex poling designs, and use them to realize multiple positive-slope PMFs, leading to multiple spectrally separable islands in Fig. 1b(iv)\cite{morrison2022}, thus achieving the goal of spectral multiplexing in a single TFLN waveguide.
To illustrate the advantages of our approach, Fig. 1c compares the calculated interference visibility $V$ for schemes (i)--(iv) from Fig. 1b, with the ideal deterministic source indicated in the top right with a star.
From (i) to (iii), as spectral purity approaches unity, the visibility improves.
However, even when spectral purity reaches near unity, multiphoton emission still limits the photon-number purity\cite{christ2012,takeoka2015}, thus reducing interference visibility for single-channel SPDC (purple region in Fig. 1c).
To overcome this trade-off, pair generation can be distributed across multiple channels, thus allowing an increase in the aggregate PGR without negatively impacting the photon-number purity\cite{meyer-scott2020}.
In our work, we leverage spectral multiplexing, illustrated in Fig. 1b(iv), to increase the visibility (orange region in Fig. 1c) and approach the ideal case (star in Fig. 1c).

To reduce the spectral correlation in JSA as described in Fig. 1b(i), the PMF needs to be either horizontal ($n_{g,s}=n_{g,p}$), vertical ($n_{g,i}=n_{g,p}$), a round region ($n_{g,s}=n_{g,i}=n_{g,p}$)\cite{mosley2008,grice2001,houde2025}, or have a positive slope\cite{kuzucu2005}.
Among these, the last has less stringent matching requirements and is less sensitive to fabrication imperfections, and thus is pursued in this work.
To achieve positive slope in the PMF, the group indices of the participating waves must satisfy $n_{g,s}>n_{g,p}>n_{g,i}$ or $n_{g,s}<n_{g,p}<n_{g,i}$.
Therefore, the signal and idler must be different either in wavelength\cite{kaneda2016}, in mode\cite{xin2022,kuttner2026,wang2026a} or in propagation direction\cite{christ2009,luo2020,liu2021,kellner2026}, resulting in additional challenges to have efficient coupling for both photons from the same port.
In our work, a PMF with positive slope is achieved for a type-II SPDC process that generates photons into two different modes: the fundamental transverse electric (TE$_0$) mode for the signal and the fundamental transverse magnetic (TM$_0$) mode for the idler.
To separate signal and idler photons and then to rotate the idler photon to TE$_0$, we use a single on-chip device that combines polarization beam splitting with polarization rotation over the wavelength range of 160 nm, which covers all four wavelength channels used in this work (see Extended Data Fig. 1).
Finally, photonic wire bonds (PWBs) are used to connect the telecom signal and idler outputs to a fiber array, thus providing stable off-chip coupling\cite{lindenmann2012} (Fig. 1a) with an average loss of 3.3 dB per bond over 160 nm (Extended Data Fig. 2).

Our devices are fabricated using electron-beam lithography followed by reactive ion etching (Ar gas) and etch-redeposition removal (heated SC-1).
Adapted\cite{chen2024} sidewall\cite{franken2026} poling is performed on fabricated waveguides, and chips are hotplate annealed (300 \textdegree C).
Fig. 1d shows photographs of four fabricated chips, each containing eight sources.
Each source consists of a 5-mm-long waveguide section featuring a customized Gaussian multi-island poling design (Extended Data Fig. 3), followed by the on-chip adiabatic PBSR and PWBs.
All the chips are fabricated at wafer scale on one 4'' TFLN wafer, and separated before the poling process.
We use a pole-after-etch approach with calibration\cite{xin2025} to achieve center wavelength accuracy, and sidewall poling to perform the full film-depth domain inversion\cite{franken2026} (Extended Data Fig. 4).
We use different poling patterns to realize devices with one, two, three, and four islands, and align the signal and idler wavelengths of each island with commercial CWDM channels (see Methods).
More details about the device fabrication and poling method are discussed in the Methods section.

\subsection{Characterization}

We first characterize the joint spectral intensity ($\mathrm{JSI}=|\mathrm{JSA}|^2$) of fabricated devices using both sum-frequency generation (SFG)\cite{kaneda2020} (Fig. 2a) and SPDC (Fig. 2b) approaches.
SFG experimental results, shown in Fig. 2c, exhibit well-separated, positive-sloped phase-matching bands with a Gaussian lineshape in close agreement with the design (Extended Data Fig. 3d).
The product of the experimentally measured PMF and a theoretical Gaussian PEF can be used to estimate the JSI and optimize the pump bandwidth.
To experimentally evaluate the JSI, we use SPDC (Fig. 2d): we pump the devices with a shaped visible femtosecond pulse and probe the JSI by time-of-flight (TOF) spectroscopy (see Methods).
The number and locations of the measured JSI islands are in good agreement with the classical SFG measurements, connecting the classically measured nonlinear transfer function to the quantum emission.
For each boxed island in the measured JSI, we perform singular-value decomposition (SVD) of the square root of the measured JSI.
Assuming flat joint spectral phase within the selected spectral window, the resulting amplitude-only purity estimates range from 99.50\% to 99.89\%.
This inferred purity is comparable to the best SPDC purity measured on any platform\cite{faleo2026,pickston2021}, and exceeds values previously reported for integrated photonics platforms\cite{xin2022,kuttner2026,wang2026a,ma2023}.
We note that JSI measurements provide an upper bound of the spectral purity, as spectral phase correlations in JSA\cite{davis2020} can negatively impact it.

\begin{figure}[tbp]
\centering
\includegraphics[width=\textwidth]{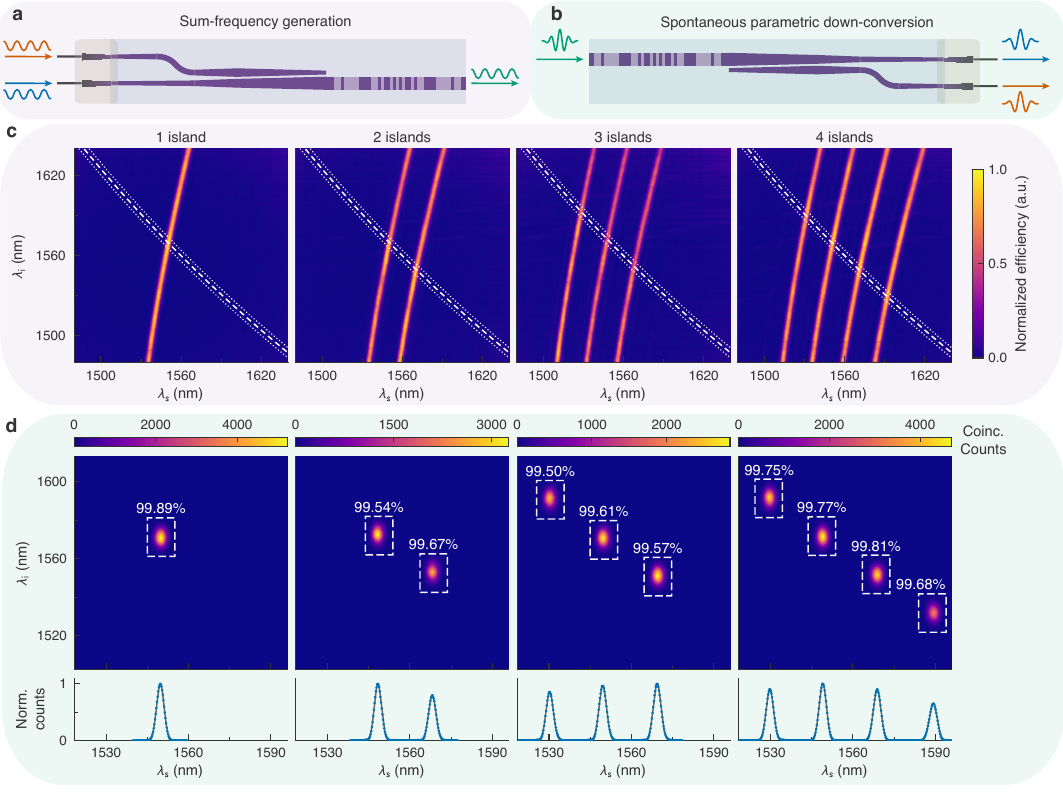}
\caption{\textbf{Measured classical phase-matching function and quantum joint spectral intensity for multi-island sources.} \textbf{a}, Experimental scheme for sum-frequency generation (SFG) process used to characterize the phase-matching function with two continuous-wave telecom pumps.
The chip is operated in reverse and the PBSR is used to combine the two TE$_0$ inputs, converting the idler to TM$_0$ while maintaining the signal to be TE$_0$.
\textbf{b}, Experimental scheme for spontaneous parametric down-conversion (SPDC) used to characterize the joint spectral intensity using a pulsed visible pump.
\textbf{c}, Normalized SFG efficiency for devices with one, two, three, and four Gaussian-island designs using the scheme in a.
The white dashed line and dotted lines mark energy conservation for the peak (780.00 nm) and FWHM (2.10 nm) for the SPDC pulsed pump, respectively.
\textbf{d}, Joint spectral intensities (JSI) measured with time-of-flight spectroscopy using the scheme in b.
Dashed boxes define the spectral windows used for the amplitude-only purity estimates printed above each island.
The bottom panel shows the signal spectrum by summing up JSI over idler wavelengths (points, representing 0.24-nm-wide bins) with a Gaussian fit (solid line).}
\label{fig:2}
\end{figure}

Next, we characterize the coincidence rates between the signal and idler (Fig. 3a(i)) at different pump powers, and use them to obtain (see Methods) the on-chip PGR (Fig. 3b) and CAR (Fig. 3c).
By performing a linear fit of PGR in the low-pump regime, and taking into account the input facet coupling loss of 12.2 $\pm$ 0.4 dB, we estimate an on-chip brightness of 26.7 $\pm$ 3.1 MHz/mW (1.623 $\pm$ 0.029 MHz/mW when referred to the pump power before the chip) for the four-island device.
The brightness trend as a function of the number of islands is a result of the target function selection in the optimization algorithm (see Supplementary Information).

\begin{figure}[tbp]
\centering
\includegraphics[width=\textwidth]{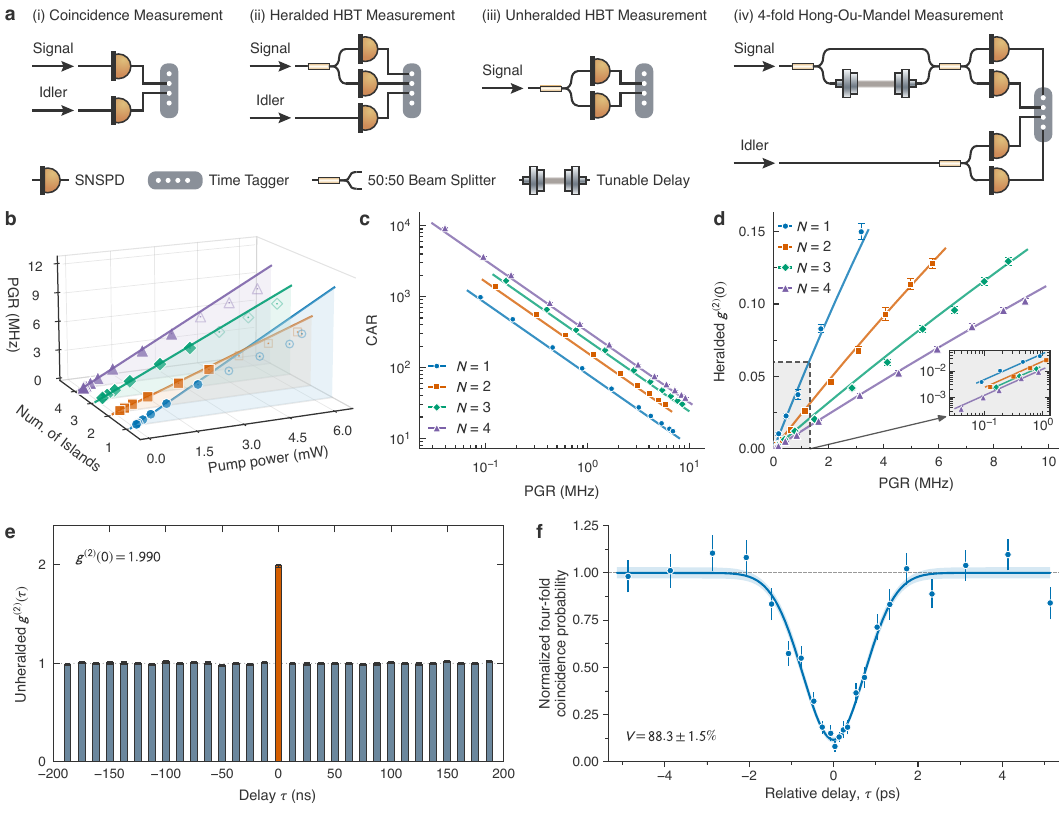}
\caption{\textbf{Characterization of spectrally multiplexed heralded single-photon sources and single-source Hong-Ou-Mandel interference.} \textbf{a}, Measurement schemes for characterization of the sources. (i) Signal--idler coincidence measurement scheme.
The signal and idler photons are each sent to superconducting nanowire single-photon detectors (SNSPDs), and a time tagger measures the coincidence. (ii) Heralded Hanbury Brown and Twiss (HBT) measurement scheme.
The signal is sent to a 50:50 beam splitter and heralded by the idler, where three-fold coincidence is detected. (iii) Unheralded HBT measurement scheme.
The HBT in (ii) without heralding, where two-fold coincidence is detected. (iv) Single-source four-fold Hong-Ou-Mandel (HOM) interference measurement scheme using photons from different pump cycles.
The early and late pulses are aligned by adding a time delay of one pump period.
Four-fold coincidence between signal and idler photons from two different pulses is detected at different relative optical delays for the signal photons.
\textbf{b}, Pair generation rate (PGR) versus pump power for devices with $N=1\text{--}4$ spectral islands measured with scheme a(i).
Filled data points and hollow data points are measurement data, in the low-power and high-power regimes, respectively.
Solid lines are linear fits in the low-power regime.
\textbf{c}, Coincidence-to-accidental ratio (CAR) versus PGR measured with scheme a(i).
Solid lines show the theoretical model (see Methods).
The data match the theory well and show that multiplexing increases the CAR at the same PGR.
\textbf{d}, Heralded second-order correlation $g_h^{(2)}(0)$ versus PGR measured with scheme a(ii).
The solid lines show the theoretical model.
The inset shows zoomed-in low-rate data in the dashed box on logarithmic axes.
\textbf{e}, Unheralded second-order correlation $g^{(2)}(0)$ measured with scheme a(iii), indicating the spectral purity of (99.0 $\pm$ 1.5)\%.
\textbf{f}, HOM measurement result with scheme a(iv).
Normalized four-fold coincidence probability versus relative delay, with fitted visibility $V=(88.3\pm1.5)\%$.}
\label{fig:3}
\end{figure}

Fig. 3c shows the measured CAR with different PGRs at different pump powers, and the solid line shows the theoretical estimation.
High CAR represents low noise and low multiphoton emission, indicating good photon-number purity.
The four-island device has the highest CAR at the same PGR, showing the improvement of the photon-number purity by frequency multiplexing.
In the low-pump regime, with 0.02 mW of power incident on the chip facet, we measure CAR = 9290 $\pm$ 111 at an aggregated on-chip PGR = 39.6 kHz (total mean photon number $\mu=0.0494\%$) for the four-island device, achieving the highest CAR reported for pulsed-pumped integrated photonics devices\cite{williams2024a}.

The heralded Hanbury Brown and Twiss (HBT) measurement, illustrated in Fig. 3a(ii), can be used to evaluate the photon-number purity as $P=1-g_h^{(2)}(0)/2$ where $g_h^{(2)}(0)=\frac{C_\mathrm{3fold}R_h}{C_{s_1,i}C_{s_2,i}}$ is the heralded second-order correlation of the single photons (Fig. 3d)\cite{meyer-scott2020}.
By increasing the number of islands, $g_h^{(2)}(0)$ decreases, showing the advantage of multiplexing for an HSPS.
The four-island device operated at PGR = 39.6 kHz (low-pump regime) features a record-low $g_h^{(2)}(0)=(3.6\pm0.9)\times10^{-4}$ among all integrated SPDC sources, indicating a photon-number purity of (99.982 $\pm$ 0.005)\%, thus breaking the fundamental trade-off of single-channel SPDC\cite{christ2012}.

To have a better estimation of the spectral purity that takes into account the phase of JSA, we perform the unheralded HBT measurement as illustrated in Fig. 3a(iii).
Fig. 3e shows the measured $g^{(2)}(\tau)$ after normalizing to the average side peaks.
The central correlation peak gives $g^{(2)}(0)=1.990\pm0.015$, approaching that of an ideal single-mode thermal-like field with $g^{(2)}(0)=2$.
In the case of a multimode thermal field\cite{christ2011} with negligible uncorrelated background, the effective spectral purity can be expressed as $P=g^{(2)}(0)-1$, resulting in $P=(99.0\pm1.5)\%$ for the four-island device.

The actual interference visibility for system-level application of the single-photon source is sensitive to the photon purity in all degrees of freedom, which is the combination of the spectral purity and photon-number purity.
To probe that, we perform heralded HOM interference\cite{mosley2008,hong1987} between the photons from adjacent pulses using a setup illustrated in Fig. 3a(iv).
With zero relative delay, the signal photons will bunch due to the HOM interference, and result in zero four-fold coincidence counts.
We observe the photon bunching in Fig. 3f, where the normalized four-fold coincidence counts indicate a HOM interference visibility of (88.3 $\pm$ 1.5)\% from a Gaussian fit.

\subsection{Scalability and chip-to-chip indistinguishability}

Next, we characterize the performance of 40 packaged devices distributed across four chips fabricated on a single 4'' TFLN wafer (Fig. 4a).
We perform SFG measurements on all devices to obtain their PMF at room temperature (21.5 \textdegree C).
Fig. 4b shows the deviation of the PMF signal peak-wavelength from the design target for each of the 40 devices, using the same pump parameters.
The color of each measured data point indicates the total temperature required to tune each device to 1550 nm based on Extended Data Fig. 5.
Owing to the robustness of our fabrication process, we find that all the devices can be tuned to operate at 1550 nm signal peak wavelength using temperatures in the range of 14.00 \textdegree C to 45.29 \textdegree C.

\begin{figure}[tbp]
\centering
\includegraphics[width=\textwidth]{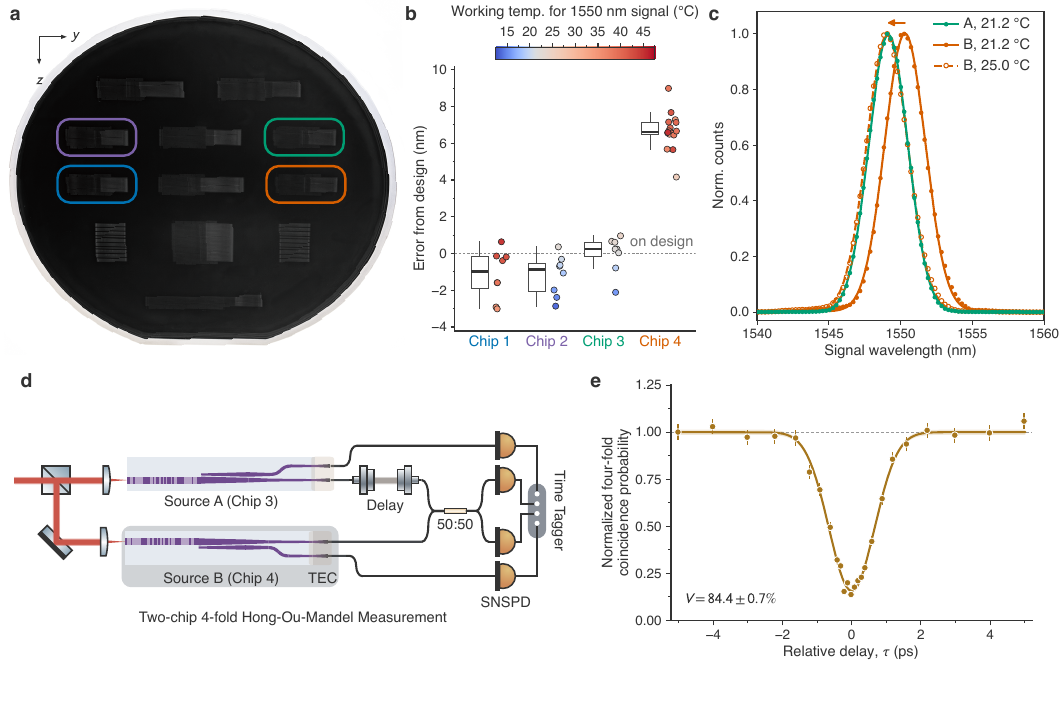}
\caption{\textbf{Wafer-scale spectral matching and Hong-Ou-Mandel interference between independent sources.} \textbf{a}, Photograph of the fabricated TFLN wafer, with the four measured chips outlined in colors corresponding to the chip labels in b.
\textbf{b}, Signal peak-wavelength offset from the design target for measured devices on each chip.
Each point represents one device.
The color of each data point indicates the temperature (temperature color bar shown on top) required to tune the signal peak to 1550 nm.
Devices on chips 1--3 have a very narrow signal peak-wavelength distribution, with small deviation ($-$3.0 nm to +0.96 nm) from the target, while chip 4 has a larger deviation (+4.2 nm to +9.0 nm).
\textbf{c}, Normalized signal spectrum of source A (chip 3) at 21.2 \textdegree C (green with filled points) and source B (chip 4) at 21.2 \textdegree C and 25.0 \textdegree C (solid orange with filled points and dashed orange with hollow points, respectively).
The points are the normalized counts per bin and the lines are Gaussian fits to the points.
Heating source B brings its peak into alignment with source A. \textbf{d}, Two-source four-fold HOM scheme, with temperature control of source B. TEC: thermoelectric cooler; SNSPD: superconducting nanowire single-photon detector.
\textbf{e}, Normalized four-fold coincidence probability versus relative delay, with fitted visibility $V=(84.4\pm0.7)\%$.
Measured with the setup scheme in d.}
\label{fig:4}
\end{figure}

As a final demonstration, we select two devices from chip 3 and chip 4 to perform the TOF spectroscopy (using the same pump parameters as before).
By adjusting the temperature of chip 3 and chip 4 to 21.2 \textdegree C and 25.0 \textdegree C, respectively, we achieve nearly perfect spectral overlap between two selected devices (Fig. 4c).
Using these conditions, we perform the four-fold HOM measurement between the two independent sources (scheme shown in Fig. 4d).
Fig. 4e shows the normalized four-fold coincidence counts, with a visibility of (84.4 $\pm$ 0.7)\% without any background subtraction.
This result demonstrates mutual indistinguishability between the two sources fabricated on the same wafer, paving the way for large-scale quantum networks and quantum computation systems.

\section{Discussion}

In summary, we have demonstrated an integrated TFLN source architecture that combines joint spectrum engineering, on-chip PBSR integration, PWB packaging, and wafer-scale fabrication with interference between independently fabricated chips from the same wafer.
Dispersion and domain engineering produce multiple near-Gaussian phase-matching islands, allowing spectral multiplexing, which improves the photon-number purity while preserving high spectral purity within each channel.
With the coincidence measurement and HBT measurement, we show the advantage of spectral multiplexing as the number of channels increases.
The statistics of 40 HSPS devices from four chips fabricated using a wafer-scale process show the scalability and reproducibility of the sources.
These capabilities enable high HOM interference visibility of (84.4 $\pm$ 0.7)\% between two independent sources.

Our HSPS shows state-of-the-art performance among all integrated pulsed-pump sources in terms of JSI-inferred spectral purity (99.89\% for single channel, $>$99.50\% for multiplexing)\cite{alexander2025,paesani2020,xin2022,wang2026a,kuttner2026} and phase-sensitive purity from the unheralded $g^{(2)}(0)$ ((99.0 $\pm$ 1.5)\%)\cite{paesani2020,xin2022,wang2026a,kuttner2026,kellner2026,ma2023}, and is comparable to the best bulk crystal (JSI-inferred spectral purity of 99.9\%)\cite{faleo2026}.
Our multiplexed HSPS also features a record-low $g_h^{(2)}(0)$ ($(3.6\pm0.9)\times10^{-4}$) among integrated platforms, and is on par with the state-of-the-art conventional bulk waveguides ($(3.4\pm0.04)\times10^{-4}$)\cite{yu2022a,sangeeta2025}.
As a key component of a scalable photonic quantum system, our work is the first demonstration of chip-to-chip HOM interference with integrated SPDC devices\cite{aboussouan2010,samara2021}, as well as the highest heralded HOM visibility ((84.4 $\pm$ 0.7)\% in our work) between waveguides on the TFLN platform ((71 $\pm$ 3)\%)\cite{kuttner2026,kellner2026}.

Reduced unheralded HBT measured purity ((99.0 $\pm$ 1.5)\%) can arise from pump chirp\cite{graffitti2018a,xin2022} associated with pulse-shaper misalignment and the coupling objective (644 fs against a 603 fs transform limit, see Methods), which introduces phase correlations between the signal and idler photons.
The single-chip HOM also probes the purity with visibility of (88.3 $\pm$ 1.5)\%, and this is limited by multiphoton emission, which is not included in unheralded HBT and JSI measurements, as well as mode mismatch and experimental drift.
The lower two-chip visibility of (84.4 $\pm$ 0.7)\% might be due to additional spectral mismatch and differences between the pump pulses incident on the two chips.
Improved setup stability, reduced optical loss, tighter temperature control, and more uniform TFLN films could help improve the visibility.

In this work, frequency channels are measured one at a time and aggregated afterwards.
High aggregated PGR across frequency channels offers a promising route to higher single-photon output rates with feed-forward control, which will reveal the expected multiplexing gain.
Future implementations could use optical switches\cite{kaneda2019,meyer-scott2020,ekici2025}, integrated on the same platform, to route selected photons based on the detection of heralding photons for broadband applications where the exact frequency is unimportant.
Alternatively, frequency conversion can be used to convert all the frequency channels into one target frequency window\cite{joshi2018,hiemstra2020}, ensuring the photon indistinguishability from all channels, making it suitable for quantum interference.

The combination of high-purity multiplexed channels and interference between independently fabricated chips provides a route towards multiplexed entanglement generation and multiphoton-state preparation.
Coherent excitation with early and late pump pulses prepared using a phase-stabilized unbalanced Mach--Zehnder interferometer could extend the devices to time-bin-entangled Bell-state generation\cite{finco2024}.
The nearly factorable spectral islands are particularly relevant to proposed zero-added-loss multiplexing architectures, in which frequency-resolved Bell-state measurements herald entanglement across multiple spectral channels\cite{chen2023,shapiro2025,tsujimoto2026,sinclair2014,krovi2016}.
Implementing Bell-state generation with our device can support high-rate and high-fidelity entanglement distribution for large-scale quantum networks or fundamental tests\cite{giustina2015}.
For photonic quantum computing, arrays of packaged sources could supply parallel heralded photons for multiphoton interference and preparation of entangled resource states\cite{alexander2025}, with the implementation of feed-forward selection.

\section{Methods}

\subsection{Device fabrication}

Devices are fabricated on commercially available 4'' TFLN-on-insulator wafers (NanoLN).
The nominal material stack consists of a 600 nm X-cut, 5\% MgO-doped LN device layer on a 2 \textmu m buried oxide layer and a 550 \textmu m silicon handle.
The nonlinear waveguides are designed for type-II SPDC with the pump and idler occupying the TM$_0$ spatial mode and signal occupying the TE$_0$ mode.
The nonlinear conversion section, in which the SPDC interaction occurs, is 5 mm long, with a top width of 1.5 \textmu m and an etch depth of 300 nm.
Extended Data Fig. 6 shows a simulation of the PMF slope as well as phase mismatch sensitivity to top width variation.
The ideal source needs to have a positive slope, while minimizing the sensitivity to top width to ensure the electron-beam lithography (EBL) error does not distort the PMF.
The cross-section geometry we use (circle in Extended Data Fig. 6) guarantees that the PMF has a positive slope required to suppress spectral correlations, as well as a low phase mismatch sensitivity to top width.

Global alignment markers are first patterned in S1822 resist on the 4'' wafer with optical lithography and dry-etched into the LN film.
Spectroscopic ellipsometry is carried out with alignment to obtain the wafer thickness distribution coarsely.
The waveguides and integrated PBSR are patterned by aligned EBL using ma-N 2405 resist with an interlayer of 20 nm plasma-enhanced chemical vapor deposition (PE-CVD) silicon nitride.
The patterns are transferred into the LN using reactive Ar-ion etch.
Following etching, the devices undergo heated SC-1 (60 \textdegree C) cleaning to remove etch redeposition, and buffered oxide etch to remove the silicon nitride interlayer.
Then, post-etch ellipsometry is performed with alignment both coarsely, to obtain the etch depth variation across the wafer, and finely with a 100 \textmu m step size along every poled region of HSPS device, to obtain the local thickness variation (primarily due to the initial film thickness variation).
After that, one chip is diced out from the wafer as a calibration chip to correct the peak wavelength of the phase-matched $\chi^{(2)}$ process.
This calibration is then used to process the remaining chips.

To define poling electrodes on each chip, we first deposit 50 nm of SiO$_2$ interlayer using inductively coupled plasma chemical vapor deposition (ICP-CVD).
Next, poling electrodes and the contact pads are patterned using EBL with 950 PMMA C4 resist and local alignment.
E-beam evaporation is used to deposit 27 nm of chromium and 125 nm of gold as electrodes.
The electrodes climb along the sidewall\cite{franken2026} of the LN waveguide leaving a 1.1 \textmu m gap on the top surface of the waveguide (Extended Data Fig. 4a).
S1822 photoresist and optical lithography are used to define contact pads.
Domain inversion is performed using the pulse shown in Extended Data Fig. 4b, featuring 240 V peak voltage, 3 ms peak hold time and 2 s total duration.
We use second-harmonic confocal microscopy\cite{rusing2019} to inspect the poled domains (Extended Data Fig. 4c).
After the poling process, the photoresist is stripped with solvents, and electrodes are removed with gold etchant and chromium etchant.

To singulate the chip and expose the waveguide facets, we define outlines of each chip using photolithography with SPR220-7.0 resist and etch through the chip using a fluorine- and argon-based reactive ion etch and Bosch etch.
The 50 nm SiO$_2$ interlayer is removed in the end after both etches.
Before packaging the chip, we perform a hotplate anneal at 300 \textdegree C for 6 h.
The chip is then affixed to a glass slide with a 16-channel fiber array positioned at $\sim$250 \textmu m from the chip output facet; the fiber array channels are aligned with the waveguides both horizontally and vertically within $\sim$30 \textmu m.
We use the Vanguard SONATA to write the PWBs using VanCore B, connecting the waveguide facet and fiber array, followed by development and then cladding of the bond region with VanClad B in the Vanguard REPRISE\cite{lindenmann2012,franken2025}.

\subsection{Multi-island Gaussian phase-matching poling design}

The poling patterns are optimized to generate the PMF with multiple Gaussian peaks within a single waveguide following the algorithm in refs. \cite{graffitti2018,morrison2022,tambasco2016,graffitti2017}.
First, we optimize the domain orientation for each coherence length\cite{fejer1992} $l_c$ of the target process (SFG or SPDC) using a greedy algorithm, assuming uniform TFLN thickness.
Finally, to account for pre- and post-etch thickness variations, each coherence length is further adjusted using the adapted poling method\cite{chen2024} (Extended Data Fig. 3a).

Since ferroelectric domain inversion in LN can only control the sign of the $\chi^{(2)}$ coefficient locally, poling can only create a binary function along the waveguide.
As such, the greedy algorithm is used to minimize the difference between the Fourier spectrum produced by this binary function and the target function $g_\mathrm{tar}(z)$, a Gaussian envelope multiplied by a sum of spatial-frequency components in our case:
\begin{equation}
g_\mathrm{tar}(z)=\frac{C}{\sigma}\exp\left[-\frac{(z-L/2)^2}{2\sigma^2}\right]P_N(z)\,\sin(k_0z),
\end{equation}
where
\begin{equation}
P_N(z)=
\begin{cases}
1, & N=1,\\[1mm]
\displaystyle\sum_{r=0}^{N/2-1}\cos\left[\frac{(2r+1)\,\delta z}{2}\right], & N\ \text{even},\\[4mm]
\displaystyle\frac{1}{2}+\sum_{r=1}^{(N-1)/2}\cos(r\,\delta z), & N\ \text{odd},\ N>1.
\end{cases}
\end{equation}

Here, $\delta$ is the distance between phase-matching peaks in k-space, and $N$ is the number of islands.
$k_0$ is the average phase mismatch of the $\chi^{(2)}$ process of interest.
Here we use $k_0=\overline{\Delta k}=\frac{1}{L}\int_0^L\Delta k(z)\,dz$ ($l_c=\pi/k_0$) taking into account that $\Delta k(z)$ is nonuniform along the waveguide ($z$ is the position along the waveguide) due to local thickness and etch depth variation.

For the equally spaced multi-peaks considered here, $k_0$ corresponds to the averaged center of all peaks.
$\sigma$ is the parameter that defines the full width at half maximum (FWHM) of the Gaussian function.
$C$ is the scaling constant for the target function.
Further discussion on the selection of $C$ can be found in the Supplementary Information.
In this work, we use $L=5$ mm, $\sigma=L/4$, $\delta=16\pi/L$, $C=756$ \textmu m so that the spacing of signal wavelength between the islands is 20 nm.
This spacing matches the spacing between channels for our fiber-based CWDM.
For each device, we obtain the position-dependent phase mismatch, $\Delta k(z)$, for an SPDC process with a 780 nm TM$_0$ pump generating a 1550 nm TE$_0$ signal photon and a 1570.13 nm TM$_0$ idler photon.

The poling function to optimize is a binary function $g_\mathrm{opt}(z)=s(\lceil z/l_c\rceil)$ where $\lceil z/l_c\rceil$ denotes the index $m$ of the unit domain along the waveguide and $s(m)\in\{-1,+1\}$ defines the domain orientation.
For the optimization algorithm, we take the sine component of the Fourier component of the poling function at $k_0$, as a function of $z$, where $z$ is the position along the waveguide.
\begin{equation}
A_\mathrm{tar(opt)}(z)=\int_0^z g_\mathrm{tar(opt)}(z')\sin(k_0z')dz'.
\end{equation}

For the actual poling function, we optimize along the waveguide to define the domain orientation with length of $l_c$ from the first one to the last one.
We initialize the first domain to be unpoled where $s(1)=-1$ and $A_\mathrm{opt}(l_c)=-\int_0^{l_c}\sin(k_0z)dz=-2l_c/\pi$.
For the $m$-th domain starting from the second domain ($m=2$), we define
\begin{gather}
e_m=A_\mathrm{tar}(ml_c)-A_\mathrm{opt}(ml_c-l_c),\\
\Delta_m=A_\mathrm{opt}(ml_c-l_c)-A_\mathrm{opt}(ml_c-2l_c),\\
\sign_p(x)=\sign[\sign(x)+0.5].
\end{gather}

The poling function is determined by
\begin{equation}
s(m)=-\sign\bigl[\sign_p(e_m)\,\sign_p(\Delta_m)\bigr]\,s(m-1).
\end{equation}

Here $\sign_p(x)$ ensures that if $x=0$, it maintains the sign of that function to be positive, leading to flipping the domain orientation for the next domain.

With the designed $s(m)$ function, we adapt the coherence length based on $\Delta k(z)$ (Extended Data Fig. 3b) to obtain the final adapted poling design
\begin{equation}
g_\mathrm{adapt}(z)=s\left[\left\lceil\frac{\int_0^z\Delta k(z')dz'}{\pi}\right\rceil\right].
\end{equation}

Given that $k_0$ is selected as the average of the $\Delta k(z)$, the total number of domains with coherence length before and after adjustment for adapted poling is equal.
The designed domain orientation function $s(m)$ can be directly applied to the adapted domains.

Extended Data Fig. 3c shows the domain design along the 5 mm region for $N=1$ and $N=4$.
From the current design, the target Gaussian function, simulated PMF, and the measured PMF are shown in Extended Data Fig. 3d with an SFG process tuning the signal wavelength only.
The measurement matches both the simulation and the target Gaussian function with the current optimization method.

\subsection{Classical phase-matching function measurement and thermal tuning}

The PMF of a device is measured at room temperature (21.5 \textdegree C) via SFG\cite{kaneda2020} by measuring the visible power output as a function of input signal and idler wavelength.
The setup scheme is in Extended Data Fig. 7a.
Two continuous-wave (CW) telecom lasers (Santec TSL-710 and TSL-570; 1480\,nm to 1640\,nm) are injected from the output (PWB fiber side) at the signal and idler wavelengths, respectively.
A fiber polarization controller at the output of each laser is used to ensure TE input into the device under test (DUT).
Thus, both lasers are combined on chip by the PBSR, with the idler converted to TM$_0$ mode.
The generated light at the visible wavelength is collected with a lensed fiber (OZ Optics) from the waveguide facet.
The visible power is recorded with a Si variable-gain avalanche photodetector (APD; Thorlabs APD440A).
To characterize the PMF $\varphi(\lambda_s,\lambda_i)$ as a function of signal and idler wavelength ($\lambda_s,\lambda_i$), we tune the idler wavelength (TSL-570) in steps with a resolution of 1 nm, and sweep the signal wavelength (TSL-710) at 40 nm/s for each idler wavelength.
APD detection is synchronized with the laser sweep using National Instruments data acquisition hardware (NI-DAQ; PCIe-6351), taking 6400 samples for each sweep.
The PMF data, normalized to the global maximum of each PMF, are shown in Fig. 2c.

The thermal tuning experiment is performed by heating the device using a customized thermal stage composed of a Peltier thermoelectric cooler (TEC) and a resistance temperature detector (RTD; NB-PTCO-165); the temperature is regulated with a TEC controller (SRS LDC502).
For the thermal tuning calibration, we perform the PMF measurement on the calibration chip mentioned in the Device Fabrication section at different temperatures.

To estimate the signal peak wavelength from the PMF measurements, we multiply the measured PMF by a Gaussian PEF $\alpha\left(\frac{1}{1/\lambda_s+1/\lambda_i}\right)$ following energy conservation to estimate the JSI.
The PEF we use here is centered at 780.006 nm with 2.97 nm FWHM (corresponding to 2.10 nm FWHM in pump intensity function) based on the pump spectrum in the experiment (Extended Data Fig. 8b).
Then we trace out the idler distribution of the JSI and obtain the signal photon spectrum.
The signal spectrum at different temperatures is shown in Extended Data Fig. 5a.
With a linear fit to the function $\lambda_s(T)=\lambda_s(T_0)+c\,(T-T_0)$, we calibrate the thermal tuning coefficient $c$ of signal peak wavelength for our SPDC process.
The experimentally measured thermal tuning coefficient is $c=-0.382\pm0.003$ nm \textdegree C$^{-1}$ with $R^2=0.9996$ (Extended Data Fig. 5b).

For the operation temperature estimation in Fig. 4b, we perform the PMF measurement at room temperature for each device, and estimate the signal peak wavelength following the above procedure.
Based on the thermal tuning coefficient extracted during calibration, we estimate the operation temperature to shift the signal photon peak wavelength to 1550 nm.

\subsection{Pump pulse preparation and pump power measurement}

The pulsed pump spectrum for the SPDC measurements is prepared by a free-space 4f pulse shaper\cite{weiner2000} (Extended Data Fig. 8a) to filter the pulse spectrum into a Gaussian lineshape with the desired bandwidth, which matches the PMF bandwidth to achieve high spectral purity.
We use a mode-locked femtosecond laser (Toptica FemtoFiber Pro) as the input of the pulse shaper.
The pulse shaper is composed of a pair of reflective holographic gratings (Thorlabs GH25-18V; $d=1800$ mm$^{-1}$) and a pair of cylindrical lenses (Thorlabs LJ1629L1-B; $f=150$ mm).
The zeroth diffraction order of the first grating is coupled into a single-mode fiber and used as the pump synchronization signal for JSI measurement.
At the Fourier plane of the 4f system, a transmission-based Gaussian filter made from a chromium photomask with an apodized Gaussian design is used to filter the input pump spectrum.

The pump repetition rate is measured with an ultrafast photoreceiver (Thorlabs RXM42AF).
The measured pump period is 12,480.3 ps, corresponding to a repetition rate of $f_\mathrm{rep}=80.13$ MHz.
The pump spectrum is measured with an optical spectrum analyzer (Yokogawa AQ6370) at 0.02 nm resolution and 0.002 nm sampling before and after the pulse shaper.
Before pulse shaping, the pump laser spectrum is centered at 776.7 nm with an FWHM of 10.4 nm (Extended Data Fig. 8b, grey).
After the shaper, the spectrum is centered at 780.0042 nm with intensity FWHM of 2.0054 nm (Extended Data Fig. 8b, teal).
A Gaussian fit to the background-subtracted spectrum gives a center wavelength of 780.006 nm and an intensity FWHM of 2.1004 nm ($R^2=0.997$) (Extended Data Fig. 8b, dashed line).
The temporal profile of the shaped pulse is measured after the second grating with an autocorrelator (APE pulseCheck) and the FWHM from the autocorrelator readout is $644$ fs.
The expected FWHM for a transform-limited pulse is 603 fs, which indicates the presence of residual pulse chirp due to imperfect pulse shaper alignment.

After the shaper, the pump passes through an attenuator which sets the pump power, and a half-wave plate, which aligns its polarization to the TM mode required for the type-II SPDC process.
An aspheric objective lens (New Focus 5722-B-H; 40$\times$ magnification, NA = 0.60) is used to focus the pump onto the input facet of the device.
The input average pump power is measured before the objective in free space with a power meter (Thorlabs S120C).
The output photons are collected into a fiber array through the PWBs.
We use a fiber wavelength-division multiplexer (WDM; 1560 nm/780 nm, PM-Optics) after the signal fiber to separate the residual pump and use a fiber-coupled power meter (Thorlabs S150C) to record the average pump power after the chip.
We measure the input pump power before and after each measurement, and record the mean, standard deviation, minimum and maximum of the output pump power throughout the measurement.

\subsection{Joint spectral intensity measurement and purity estimation}

The JSI is measured via TOF spectroscopy using a long dispersive fiber (12.1826 km SMF-28)\cite{avenhaus2009}.
We use the pulsed pump prepared as described in Extended Data Fig. 8.
For all the results in Fig. 2d, the input average pump power is 1.2 mW before the chip.
Extended Data Fig. 7b shows the setup schematic for TOF spectroscopy.
Signal and idler photons are counterpropagated through the same dispersive fiber using two telecom fiber circulators and are detected by two superconducting nanowire single-photon detectors (SNSPDs) by Photon Spot.
Long-pass filters are used before the SNSPDs to filter the visible noise from the environment and any pump leakage through the system.
The pump synchronization signal from the zeroth diffraction order of the first grating in the 4f pulse shaper is detected by an ultrafast photoreceiver (Thorlabs RXM42AF).
The detection time in both channels and the pump synchronization signal are all recorded by a time tagger (Swabian Instruments Time Tagger X).
We record the three-fold coincidence between signal, idler and pump after calibrating the arrival time difference at peak of each island.
For multi-island devices, we set the pump and signal delay for each island separately to resolve all the islands in a single measurement without filtering.
The coincidence window between signal and idler is 6 ns and between signal and pump is 4.16 ns ($1/3$ of pump period).
For each three-fold coincidence we obtain the arrival times of the two photons relative to the pump timing reference, $t_s$ and $t_i$, to construct a 2D histogram with 50 ps time bins.
The arrival times map to wavelength through the quadratic dispersion relation
\begin{equation}
t_j(\lambda)=a(\lambda-\lambda_0)^2+b(\lambda-\lambda_0)+c_j,\quad j\in\{s,i\},
\end{equation}
with $\lambda_0=1550$ nm, $a=0.382\pm0.039$ ps nm$^{-2}$ and $b=211.4\pm1.0$ ps nm$^{-1}$.
The coefficients $a$ and $b$ are calibrated with the same setup and chip, using a narrowband tunable filter with 100 pm FWHM (EXFO XTA-50 ultrafine) to select the input wavelength (1530 nm, 1550 nm, 1570 nm, 1590 nm) to the dispersive fiber.
$a,b$ and $c$ are fitted with the arrival time difference between the filtered photon and the pump pulse, averaged over five pulses for signal and idler separately, and $a,b$ are averaged between the signal and idler fits, which agree with each other within error.
The offsets $c_s$ and $c_i$ contain both the electronic and fiber delays, including the delays of the additional filter for the calibration measurements.
We only keep the arrival time difference of the signal and idler from the calibration measurement (13.28 ns).
The absolute arrival time offset from the pump synchronization is calibrated based on the fact that the peak of the histogram is generated by the peak of the pump spectrum with energy conservation ($1/\lambda_p=1/\lambda_s+1/\lambda_i,\ \lambda_p=780.0042$ nm).

Every event timestamp is converted to wavelength by inverting the dispersion relation and the events are histogrammed on a uniform 0.2365 nm grid along both axes, corresponding to 50 ps time bins.
Fig. 2d shows the resulting raw coincidence counts, without normalization or background subtraction.
All four devices are on the same chip (chip 3 in Fig. 4).
The integration times were 1.0, 3.0, 3.5 and 4.5 h for the one-, two-, three- and four-island devices.
We split the longer measurements into two or three acquisitions and merged them after aligning the island-specific coincidence delays to within 200 ps to compensate for the fiber phase drift.
Each island window used for the purity analysis contains over $1\times10^6$ coincidences.

The coincidence histogram $N(\lambda_s,\lambda_i)$ samples the JSI per unit wavelength.
We resample it by bilinear interpolation onto a uniform frequency grid with the same number of points.
We then convert it to a density per unit frequency,
\begin{equation}
S(\nu_s,\nu_i)=N(\lambda_s,\lambda_i)\frac{\lambda_s^2}{c}\frac{\lambda_i^2}{c},\quad \lambda_j=c/\nu_j.
\end{equation}

Assuming a flat spectral phase, we take the JSA as $f(\nu_s,\nu_i)=\sqrt{S(\nu_s,\nu_i)}$, normalized so that $\sum|f|^2\Delta\nu_s\Delta\nu_i=1$.
An SVD of the sampled JSA gives its singular values $s_k$.
The heralded single-photon purity follows as\cite{law2000,graffitti2018a}
\begin{equation}
P=\frac{\sum_k s_k^4}{\left(\sum_k s_k^2\right)^2}.
\end{equation}

In the multi-island devices, each island is a separate spectral channel.
We therefore compute the purity of each island inside its own rectangular window.
The windows are 10 nm along the signal axis and 20 nm along the idler axis (dashed rectangles in Fig. 2d).
The per-island purities are 99.89\% for the single-island device, 99.54\% and 99.67\% for the two-island device, 99.50--99.61\% for the three-island device and 99.68--99.81\% for the four-island device, without subtracting accidental coincidences or detector dark counts, or applying any telecom filters after the device.

For the signal photon spectrum in Fig. 4c, we used the same setup scheme and method.
The chip 3 device at 21.2 \textdegree C and chip 4 device at 25.0 \textdegree C are measured for 20 min while the chip 4 device at 21.2 \textdegree C is measured for 40 min.
The data processing follows the same procedure for signal relative arrival time.

\subsection{Coincidence and Hanbury Brown-Twiss measurements}

The measurements in Fig. 3b--e are performed with the same setup and chip (chip 3 in Fig. 4).
The signal output fiber goes to a fiber WDM as mentioned in the Pump Pulse Preparation and Pump Power Measurement section.
The telecom output of the WDM is sent to a four-channel CWDM (PM-Optics; center wavelengths: 1530 nm, 1550 nm, 1570 nm, 1590 nm with 10 nm bandwidth).
The idler output fiber is sent to another four-channel CWDM.
The corresponding pair of CWDM channels for each island is connected for measurement at each island separately.
After the CWDM, the idler photon is sent to an SNSPD (Jet Propulsion Laboratory, JPL) while the signal photon is sent to a fiber-based 50:50 beam splitter and then to two SNSPDs (Photon Spot).
Long-pass filters are used before each SNSPD to filter the visible light from environment noise and pump leakage.
A time tagger (Swabian Instruments Time Tagger X) records the singles rates $R_h$, $R_{s_1}$ and $R_{s_2}$ and the two-fold ($h\text{--}s_j$, $j=1,2$), unheralded ($s_1\text{--}s_2$) and three-fold ($h\text{--}s_1\text{--}s_2$) correlation histograms, with 50 ps bins over $\pm$200 ns.
Integration times are 30 s to 10 h depending on the pump power.
Each histogram consists of peaks separated by the pump period $12.48$ ns.
We integrate each peak over a 4 ns window.
The central peak gives the coincidence rate $C_j$ and the mean of the 30 side peaks ($\pm$15 periods) gives the accidental rate $A_j$.
With $R_s=R_{s_1}+R_{s_2}$, $C=C_1+C_2$ and $A=A_1+A_2$,
\begin{equation}
\mathrm{PGR}=\frac{R_hR_s}{C-A},\quad \eta_i=\frac{C-A}{R_s},\quad \mathrm{CAR}=\frac{C-A}{A},\quad g_h^{(2)}(0)=\frac{(C_3-A_3)R_h}{(C_1-A_1)(C_2-A_2)}.
\end{equation}

The PGR is the on-chip pair rate, and $\eta_i$ is the efficiency of the herald arm from the PPLN device to the detector (Klyshko efficiency\cite{klyshko1980}).
We obtain the brightness from a linear fit of PGR against input pump power $P$, over $P\leq2$ mW for $N=1$ and $P\leq3$ mW for $N=2$--4 for the low-gain regime in Fig. 3b.
The model curves in Fig. 3c and 3d use the mean photon number per pulse in each channel, $\mu=\mathrm{PGR}/(Nf_\mathrm{rep})$.
CAR is modeled as $\mathrm{CAR}=1/\mu$ in Fig. 3c\cite{sekatski2012}, while $g_h^{(2)}(0)$ is the theoretical prediction taking into account the multipair generation of a single-mode thermal source as well as the Klyshko efficiency $\eta_i$, which follows (see Supplementary Information)\cite{christ2012,sempere-llagostera2022}
\begin{equation}
g_h^{(2)}(0)=\frac{2\mu(2-\eta_i+3\mu+3\eta_i\mu^2+\eta_i^2\mu^3)}{(1+2\mu+\eta_i\mu^2)^2},
\end{equation}
where $\eta_i$ is the measured median for each device.
The unheralded $g^{(2)}(0)$ (Fig. 3e) is the central peak of the $s_1\text{--}s_2$ histogram divided by the mean of its 30 side peaks.
Fig. 3e is measured with a four-island device's 1550 nm channel with total integration time of 2.91 h and total coincidence counts of 340,857.

A device with $N$ islands emits into $N$ wavelength channels between 1530 and 1590 nm, and each channel was measured in separate acquisitions.
We group the acquisitions into bins of pump power, $\pm$1\% around each setpoint ($\pm$2.5\% and $\pm$3\% at 0.02 and 0.05 mW).
Repeated acquisitions of one channel in one bin are merged by summing their counts over the total integration time.
The aggregated PGR of a device is the sum of its per-channel PGRs.
Its CAR and $g_h^{(2)}(0)$ are computed from the rates summed over channels.

Error bars are one standard deviation from counting statistics.
Singles, coincidence and three-fold rates have Poisson uncertainties, $\sigma_R=\sqrt{R/T}$ for a total integration time $T$.
The uncertainty of an accidental rate is the standard error of the side-peak mean.
All the errors are propagated to PGR, CAR and $g_h^{(2)}$ to first order, treating the rates as independent.
For multiplexed devices, we add variances when summing channels.
The pump-power error bars combine the power fluctuation within each acquisition with the spread between acquisitions.
For the unheralded $g^{(2)}(0)$, the shot noise of the central peak was combined with the standard error of the side-peak mean.

\subsection{Hong-Ou-Mandel interference}

We use the same setup for pump preparation as discussed above.
For single-chip HOM, we interfere photons generated by two adjacent pulses, using the setup illustrated in Fig. 3a(iv).
The idler photons are sent directly to a 50:50 fiber beam splitter (BS) to separate the two pulses and are detected by two SNSPDs (JPL) ($h_1,h_2$).
The signal photons are sent to the 1560 nm/780 nm WDM, the CWDM 1550 nm channel as mentioned in the previous sections, and then to a 50:50 fiber BS to separate the two pulses.
Afterwards, a fixed fiber delay is introduced in one path to provide delay of one pump period $T_p=12.48$ ns.
To sweep the relative delay for HOM interference, a fiber-coupled motorized delay line (Newport MDL-1-6-FA-P) is used.
Both paths of signal go to the fiber polarization controllers and then in-line polarizers to ensure the polarization is the same for the interference.
One additional polarization controller is added to one path after the in-line polarizer to compensate for the polarization mismatch in the single-mode fiber after the in-line polarizer.
Both paths go to one 50:50 fiber beam splitter for the interference.
We use a polarimeter (Thorlabs PAX1000IR2) to ensure the polarization states at the beam splitter output arms are identical before each measurement.
Then both arms are collected by SNSPDs (Photon Spot) ($s_1,s_2$).
All four SNSPDs have long-pass filters to filter the pump leakage and visible noise.
The arrival times are recorded by the time tagger (Swabian Instruments Time Tagger X).
For single-chip HOM, the data in Fig. 3f are measured using the one-island device on chip 3 in Fig. 4.
The input pump power is 3.2 mW.
The electronic delays are applied to the two idler channels to align the early pulse and late pulse arrival time.
Given that the two output arms of the 50:50 BS have equal probability to have early and late pulses of idler photons, the two idler channels' early and late assignments are exchanged by shifting the delay by $\mp T_p$ and the coincidence events are averaged over both assignments.

For the two-chip HOM, we use a dispersion-compensated 50:50 free-space BS (Thorlabs UFBS5050) before the half-wave plate to split the pump pulse and use identical waveplates and objectives to couple to the two packaged chips (Chip 3 and Chip 4 in Fig. 4).
We use a thermal stage for Chip 4, which is composed of a Peltier TEC and an RTD (NB-PTCO-165).
The temperature is regulated with a TEC controller (SRS LDC502).
For the measurement in Fig. 4e, we use the same one-island device as the single-chip HOM at 21.2 \textdegree C to interfere with the one-island device on Chip 4 at 25.0 \textdegree C.
The idler photons from both chips go to two SNSPDs (JPL) directly to herald the signal ($h_1,h_2$).
The signal photons from both chips go to the 1550 nm channels of the two CWDMs, and then one of the photons goes to the motorized delay line.
Both photons go to the 50:50 BS for interference with polarization controllers and in-line polarizers, the same as the single-chip HOM above.
The output of the BS goes to the SNSPDs (Photon Spot) similar to the single-chip HOM ($s_1,s_2$).
The input pump power for Chip 3 is 2.04 mW and for Chip 4 is 2.26 mW.

For both measurements, the delay is swept over 10 ps around the zero delay in steps down to 100 fs.
For single-chip HOM, we record 23 delays with 573 continuous acquisitions of 3 min integration.
The total acquisition time is 28.65 h and for each delay setting the total acquisition time is 60 min to 135 min depending on the four-fold coincidence rate.
For two-chip HOM, we record 25 delay settings with 4 acquisitions of 2 min integration per delay setting (8 min per delay setting) and the total measurement time is 200 min.
For both measurements we use a 4 ns coincidence window for the coincidence counting.
For each acquisition of duration $\tau$, we normalize the four-fold count $N_4$ by the rate expected for distinguishable photons,
\begin{equation}
P_4=\frac{N_4f_\mathrm{rep}\tau}{N_{s_1h_1}N_{s_2h_2}+N_{s_1h_2}N_{s_2h_1}},
\end{equation}
where $N_{s_jh_k}$ are the herald--signal two-fold counts.
For distinguishable photons $P_4=1$, independent of detection efficiencies and pump power in the low-gain regime.
Repeated acquisitions are averaged with weights proportional to integration time, and no background or accidentals are subtracted for the HOM data.
We fit the measurement results $P_4(\tau)=B[1-V\exp(-(\tau-\tau_0)^2/(2\sigma^2))]$ by weighted least squares, with Poisson error bars.
The visibilities for single-chip HOM in Fig. 3f ($V=(88.3\pm1.5)\%$) and two-chip HOM in Fig. 4e ($V=(84.4\pm0.7)\%$) are both from the fitting results.
The corresponding dip widths (FWHM) are 1.72 $\pm$ 0.10 ps and 1.55 $\pm$ 0.05 ps.

We also obtain the mean photon number from the same experimental configuration to ensure the multiphoton emission is low.
For single-chip HOM, the mean photon number is
\begin{equation}
\mu=\frac{R_{s_1}+R_{s_2}}{f_\mathrm{rep}\sum_{j,k}\widetilde{C}_{s_jh_k}/R_{h_k}},
\end{equation}
where $\widetilde{C}_{s_jh_k}=C_{s_jh_k}-R_{s_j}R_{h_k}/f_\mathrm{rep}$ is the two-fold true coincidence rate, and the mean photon numbers for the two idler delay settings are averaged.
For two-chip HOM, the mean photon numbers for the two sources are
\begin{equation}
\mu_1=\frac{R_{h_1}}{f_\mathrm{rep}}\frac{R_{s_1}\widetilde{C}_{s_2h_2}-R_{s_2}\widetilde{C}_{s_1h_2}}{\Delta},\quad \mu_2=\frac{R_{h_2}}{f_\mathrm{rep}}\frac{R_{s_2}\widetilde{C}_{s_1h_1}-R_{s_1}\widetilde{C}_{s_2h_1}}{\Delta},
\end{equation}
where $\Delta=\widetilde{C}_{s_1h_1}\widetilde{C}_{s_2h_2}-\widetilde{C}_{s_1h_2}\widetilde{C}_{s_2h_1}$.
For the single-chip HOM, the mean photon number during the measurement is $\mu=0.031\text{--}0.038$.
This range is due to the input pump power coupling drift over 28.65 h.
For the two-chip HOM, Chip 3 is operating at $\mu_1=0.0395$ while Chip 4 is at $\mu_2=0.0244$.

\subsection{Data availability}

Source data are provided with this paper.
All other data that support the findings of this study are available from the corresponding authors upon reasonable request.

\subsection{Code availability}

The code used for the poling-pattern optimization and for the data analysis is available from the corresponding authors upon reasonable request.

\bibliography{references}

@article{knill2001,
  author  = {Knill, E. and Laflamme, R. and Milburn, G. J.},
  title   = {{A scheme for efficient quantum computation with linear optics}},
  journal = {Nature},
  volume  = {409},
  pages   = {46--52},
  year    = {2001},
  doi     = {10.1038/35051009}
}

@article{kimble2008,
  author  = {Kimble, H. J.},
  title   = {{The quantum internet}},
  journal = {Nature},
  volume  = {453},
  pages   = {1023--1030},
  year    = {2008},
  doi     = {10.1038/nature07127}
}

@article{alexander2025,
  author  = {{PsiQuantum team}},
  title   = {{A manufacturable platform for photonic quantum computing}},
  journal = {Nature},
  volume  = {641},
  pages   = {876--883},
  year    = {2025},
  doi     = {10.1038/s41586-025-08820-7}
}

@article{chen2023,
  author  = {Chen, Kevin C. and Dhara, Prajit and Heuck, Mikkel and Lee, Yuan and Dai, Wenhan and Guha, Saikat and Englund, Dirk},
  title   = {{Zero-added-loss entangled-photon multiplexing for ground- and space-based quantum networks}},
  journal = {Phys. Rev. Appl.},
  volume  = {19},
  pages   = {054029},
  year    = {2023},
  doi     = {10.1103/PhysRevApplied.19.054029}
}

@article{caspani2017,
  author  = {Caspani, Lucia and Xiong, Chunle and Eggleton, Benjamin J. and Bajoni, Daniele and Liscidini, Marco and Galli, Matteo and Morandotti, Roberto and Moss, David J.},
  title   = {{Integrated sources of photon quantum states based on nonlinear optics}},
  journal = {Light Sci. Appl.},
  volume  = {6},
  pages   = {e17100},
  year    = {2017},
  doi     = {10.1038/lsa.2017.100}
}

@article{meyer-scott2020,
  author  = {Meyer-Scott, Evan and Silberhorn, Christine and Migdall, Alan},
  title   = {{Single-photon sources: Approaching the ideal through multiplexing}},
  journal = {Rev. Sci. Instrum.},
  volume  = {91},
  pages   = {041101},
  year    = {2020},
  doi     = {10.1063/5.0003320}
}

@article{graffitti2018a,
  author  = {Graffitti, Francesco and Kelly-Massicotte, J{\'e}r{\'e}my and Fedrizzi, Alessandro and Bra{\'n}czyk, Agata M.},
  title   = {{Design considerations for high-purity heralded single-photon sources}},
  journal = {Phys. Rev. A},
  volume  = {98},
  pages   = {053811},
  year    = {2018},
  doi     = {10.1103/PhysRevA.98.053811}
}

@article{christ2012,
  author  = {Christ, Andreas and Silberhorn, Christine},
  title   = {{Limits on the deterministic creation of pure single-photon states using parametric down-conversion}},
  journal = {Phys. Rev. A},
  volume  = {85},
  pages   = {023829},
  year    = {2012},
  doi     = {10.1103/PhysRevA.85.023829}
}

@article{slussarenko2017,
  author  = {Slussarenko, Sergei and Weston, Morgan M. and Chrzanowski, Helen M. and Shalm, Lynden K. and Verma, Varun B. and Nam, Sae Woo and Pryde, Geoff J.},
  title   = {{Unconditional violation of the shot-noise limit in photonic quantum metrology}},
  journal = {Nat. Photonics},
  volume  = {11},
  pages   = {700--703},
  year    = {2017},
  doi     = {10.1038/s41566-017-0011-5}
}

@article{aharonovich2016,
  author  = {Aharonovich, Igor and Englund, Dirk and Toth, Milos},
  title   = {{Solid-state single-photon emitters}},
  journal = {Nat. Photonics},
  volume  = {10},
  pages   = {631--641},
  year    = {2016},
  doi     = {10.1038/nphoton.2016.186}
}

@article{senellart2017,
  author  = {Senellart, Pascale and Solomon, Glenn and White, Andrew},
  title   = {{High-performance semiconductor quantum-dot single-photon sources}},
  journal = {Nat. Nanotechnol.},
  volume  = {12},
  pages   = {1026--1039},
  year    = {2017},
  doi     = {10.1038/nnano.2017.218}
}

@article{main2025,
  author  = {Main, D. and Drmota, P. and Nadlinger, D. P. and Ainley, E. M. and Agrawal, A. and Nichol, B. C. and Srinivas, R. and Araneda, G. and Lucas, D. M.},
  title   = {{Distributed quantum computing across an optical network link}},
  journal = {Nature},
  volume  = {638},
  pages   = {383--388},
  year    = {2025},
  doi     = {10.1038/s41586-024-08404-x}
}

@article{hong1986,
  author  = {Hong, C. K. and Mandel, L.},
  title   = {{Experimental realization of a localized one-photon state}},
  journal = {Phys. Rev. Lett.},
  volume  = {56},
  pages   = {58--60},
  year    = {1986},
  doi     = {10.1103/PhysRevLett.56.58}
}

@article{schupp2021,
  author  = {Schupp, J. and Krcmarsky, V. and Krutyanskiy, V. and Meraner, M. and Northup, T. E. and Lanyon, B. P.},
  title   = {{Interface between trapped-ion qubits and traveling photons with close-to-optimal efficiency}},
  journal = {PRX Quantum},
  volume  = {2},
  pages   = {020331},
  year    = {2021},
  doi     = {10.1103/PRXQuantum.2.020331}
}

@article{thomas2022,
  author  = {Thomas, Philip and Ruscio, Leonardo and Morin, Olivier and Rempe, Gerhard},
  title   = {{Efficient generation of entangled multiphoton graph states from a single atom}},
  journal = {Nature},
  volume  = {608},
  pages   = {677--681},
  year    = {2022},
  doi     = {10.1038/s41586-022-04987-5}
}

@article{zhai2022,
  author  = {Zhai, Liang and Nguyen, Giang N. and Spinnler, Clemens and Ritzmann, Julian and L{\"o}bl, Matthias C. and Wieck, Andreas D. and Ludwig, Arne and Javadi, Alisa and Warburton, Richard J.},
  title   = {{Quantum interference of identical photons from remote GaAs quantum dots}},
  journal = {Nat. Nanotechnol.},
  volume  = {17},
  pages   = {829--833},
  year    = {2022},
  doi     = {10.1038/s41565-022-01131-2}
}

@article{paesani2020,
  author  = {Paesani, S. and Borghi, M. and Signorini, S. and Ma{\"\i}nos, A. and Pavesi, L. and Laing, A.},
  title   = {{Near-ideal spontaneous photon sources in silicon quantum photonics}},
  journal = {Nat. Commun.},
  volume  = {11},
  pages   = {2505},
  year    = {2020},
  doi     = {10.1038/s41467-020-16187-8}
}

@article{wang2020,
  author  = {Wang, Jianwei and Sciarrino, Fabio and Laing, Anthony and Thompson, Mark G.},
  title   = {{Integrated photonic quantum technologies}},
  journal = {Nat. Photonics},
  volume  = {14},
  pages   = {273--284},
  year    = {2020},
  doi     = {10.1038/s41566-019-0532-1}
}

@article{spring2017,
  author  = {Spring, Justin B. and Mennea, Paolo L. and Metcalf, Benjamin J. and Humphreys, Peter C. and Gates, James C. and Rogers, Helen L. and S{\"o}ller, Christoph and Smith, Brian J. and Kolthammer, W. Steven and Smith, Peter G. R. and Walmsley, Ian A.},
  title   = {{Chip-based array of near-identical, pure, heralded single-photon sources}},
  journal = {Optica},
  volume  = {4},
  pages   = {90--96},
  year    = {2017},
  doi     = {10.1364/OPTICA.4.000090}
}

@article{vandekerckhove2026,
  author  = {Vandekerckhove, Tom and {De Witte}, Jasper and {De Jaeger}, Lisa and Vissers, Ewoud and Janssen, Sofie and Verheyen, Peter and Singh, Neha and Bode, Dieter and Davi, Martin and Ferraro, Filippo and Absil, Philippe and Balakrishnan, Sadhishkumar and {Van Campenhout}, Joris and {Van Thourhout}, Dries and Roelkens, G{\"u}nther and Clemmen, St{\'e}phane and Kuyken, Bart},
  title   = {{A scalable quadratic nonlinear silicon photonics platform with printable entangled photon-pair sources}},
  journal = {Laser Photonics Rev.},
  volume  = {20},
  pages   = {e01357},
  year    = {2026},
  doi     = {10.1002/lpor.202501357}
}

@article{grice2001,
  author  = {Grice, W. P. and U'Ren, A. B. and Walmsley, I. A.},
  title   = {{Eliminating frequency and space-time correlations in multiphoton states}},
  journal = {Phys. Rev. A},
  volume  = {64},
  pages   = {063815},
  year    = {2001},
  doi     = {10.1103/PhysRevA.64.063815}
}

@article{mosley2008,
  author  = {Mosley, Peter J. and Lundeen, Jeff S. and Smith, Brian J. and Wasylczyk, Piotr and U'Ren, Alfred B. and Silberhorn, Christine and Walmsley, Ian A.},
  title   = {{Heralded generation of ultrafast single photons in pure quantum states}},
  journal = {Phys. Rev. Lett.},
  volume  = {100},
  pages   = {133601},
  year    = {2008},
  doi     = {10.1103/PhysRevLett.100.133601}
}

@article{branczyk2011,
  author  = {Bra{\'n}czyk, Agata M. and Fedrizzi, Alessandro and Stace, Thomas M. and Ralph, Tim C. and White, Andrew G.},
  title   = {{Engineered optical nonlinearity for quantum light sources}},
  journal = {Opt. Express},
  volume  = {19},
  pages   = {55--65},
  year    = {2011},
  doi     = {10.1364/OE.19.000055}
}

@article{collins2013,
  author  = {Collins, M. J. and Xiong, C. and Rey, I. H. and Vo, T. D. and He, J. and Shahnia, S. and Reardon, C. and Krauss, T. F. and Steel, M. J. and Clark, A. S. and Eggleton, B. J.},
  title   = {{Integrated spatial multiplexing of heralded single-photon sources}},
  journal = {Nat. Commun.},
  volume  = {4},
  pages   = {2582},
  year    = {2013},
  doi     = {10.1038/ncomms3582}
}

@article{xiong2016,
  author  = {Xiong, C. and Zhang, X. and Liu, Z. and Collins, M. J. and Mahendra, A. and Helt, L. G. and Steel, M. J. and Choi, D.-Y. and Chae, C. J. and Leong, P. H. W. and Eggleton, B. J.},
  title   = {{Active temporal multiplexing of indistinguishable heralded single photons}},
  journal = {Nat. Commun.},
  volume  = {7},
  pages   = {10853},
  year    = {2016},
  doi     = {10.1038/ncomms10853}
}

@article{kaneda2019,
  author  = {Kaneda, F. and Kwiat, P. G.},
  title   = {{High-efficiency single-photon generation via large-scale active time multiplexing}},
  journal = {Sci. Adv.},
  volume  = {5},
  pages   = {eaaw8586},
  year    = {2019},
  doi     = {10.1126/sciadv.aaw8586}
}

@article{xin2025,
  author  = {Xin, C. J. and Lu, Shengyuan and Yang, Jiayu and Shams-Ansari, Amirhassan and Desiatov, Boris and Magalh{\~a}es, Let{\'\i}cia S. and Ghosh, Soumya S. and McGee, Erin and Renaud, Dylan and Achuthan, Nicholas and Zvyagintsev, Arseniy and {Barton III}, David and Sinclair, Neil and Lon{\v{c}}ar, Marko},
  title   = {{Wavelength-accurate and wafer-scale process for nonlinear frequency mixers in thin-film lithium niobate}},
  journal = {Commun. Phys.},
  volume  = {8},
  pages   = {136},
  year    = {2025},
  doi     = {10.1038/s42005-025-02068-3}
}

@article{santandrea2019,
  author  = {Santandrea, Matteo and Stefszky, Michael and Ansari, Vahid and Silberhorn, Christine},
  title   = {{Fabrication limits of waveguides in nonlinear crystals and their impact on quantum optics applications}},
  journal = {New J. Phys.},
  volume  = {21},
  pages   = {033038},
  year    = {2019},
  doi     = {10.1088/1367-2630/aaff13}
}

@article{joshi2018,
  author  = {Joshi, Chaitali and Farsi, Alessandro and Clemmen, St{\'e}phane and Ramelow, Sven and Gaeta, Alexander L.},
  title   = {{Frequency multiplexing for quasi-deterministic heralded single-photon sources}},
  journal = {Nat. Commun.},
  volume  = {9},
  pages   = {847},
  year    = {2018},
  doi     = {10.1038/s41467-018-03254-4}
}

@article{grimaupuigibert2017,
  author  = {{Grimau Puigibert}, M. and Aguilar, G. H. and Zhou, Q. and Marsili, F. and Shaw, M. D. and Verma, V. B. and Nam, S. W. and Oblak, D. and Tittel, W.},
  title   = {{Heralded single photons based on spectral multiplexing and feed-forward control}},
  journal = {Phys. Rev. Lett.},
  volume  = {119},
  pages   = {083601},
  year    = {2017},
  doi     = {10.1103/PhysRevLett.119.083601}
}

@article{hiemstra2020,
  author  = {Hiemstra, T. and Parker, T. F. and Humphreys, P. and Tiedau, J. and Beck, M. and Karpi{\'n}ski, M. and Smith, B. J. and Eckstein, A. and Kolthammer, W. S. and Walmsley, I. A.},
  title   = {{Pure single photons from scalable frequency multiplexing}},
  journal = {Phys. Rev. Appl.},
  volume  = {14},
  pages   = {014052},
  year    = {2020},
  doi     = {10.1103/PhysRevApplied.14.014052}
}

@article{yu2022a,
  author  = {Yu, Hao and Yuan, Chenzhi and Zhang, Ruiming and Zhang, Zichang and Li, Hao and Wang, You and Deng, Guangwei and You, Lixing and Song, Haizhi and Wang, Zhiming and Guo, Guang-Can and Zhou, Qiang},
  title   = {{Spectrally multiplexed indistinguishable single-photon generation at telecom-band}},
  journal = {Photonics Res.},
  volume  = {10},
  pages   = {1417--1429},
  year    = {2022},
  doi     = {10.1364/PRJ.450731}
}

@article{xu2022a,
  author  = {Xu, Bo-Yu and Chen, Li-Kun and Lin, Jin-Tian and Feng, Lan-Tian and Niu, Rui and Zhou, Zhi-Yuan and Gao, Ren-Hong and Dong, Chun-Hua and Guo, Guang-Can and Gong, Qi-Huang and Cheng, Ya and Xiao, Yun-Feng and Ren, Xi-Feng},
  title   = {{Spectrally multiplexed and bright entangled photon pairs in a lithium niobate microresonator}},
  journal = {Sci. China Phys. Mech. Astron.},
  volume  = {65},
  pages   = {294262},
  year    = {2022},
  doi     = {10.1007/s11433-022-1926-0}
}

@article{zhu2021,
  author  = {Zhu, Di and Shao, Linbo and Yu, Mengjie and Cheng, Rebecca and Desiatov, Boris and Xin, C. J. and Hu, Yaowen and Holzgrafe, Jeffrey and Ghosh, Soumya and Shams-Ansari, Amirhassan and Puma, Eric and Sinclair, Neil and Reimer, Christian and Zhang, Mian and Lon{\v{c}}ar, Marko},
  title   = {{Integrated photonics on thin-film lithium niobate}},
  journal = {Adv. Opt. Photonics},
  volume  = {13},
  pages   = {242--352},
  year    = {2021},
  doi     = {10.1364/AOP.411024}
}

@misc{maeder2026,
  author       = {Maeder, Andreas and Chapman, Robert J. and Grange, Rachel},
  title        = {{Thin-film lithium niobate photonics for quantum technologies}},
  howpublished = {\emph{Nat. Rev. Phys.} \url{https://doi.org/10.1038/s42254-026-01003-x}},
  year         = {2026}
}

@article{zhao2020,
  author  = {Zhao, Jie and Ma, Chaoxuan and R{\"u}sing, Michael and Mookherjea, Shayan},
  title   = {{High quality entangled photon pair generation in periodically poled thin-film lithium niobate waveguides}},
  journal = {Phys. Rev. Lett.},
  volume  = {124},
  pages   = {163603},
  year    = {2020},
  doi     = {10.1103/PhysRevLett.124.163603}
}

@article{boes2023,
  author  = {Boes, Andreas and Chang, Lin and Langrock, Carsten and Yu, Mengjie and Zhang, Mian and Lin, Qiang and Lon{\v{c}}ar, Marko and Fejer, Martin and Bowers, John and Mitchell, Arnan},
  title   = {{Lithium niobate photonics: Unlocking the electromagnetic spectrum}},
  journal = {Science},
  volume  = {379},
  pages   = {eabj4396},
  year    = {2023},
  doi     = {10.1126/science.abj4396}
}

@article{hu2025a,
  author  = {Hu, Yaowen and Zhu, Di and Lu, Shengyuan and Zhu, Xinrui and Song, Yunxiang and Renaud, Dylan and Assumpcao, Daniel and Cheng, Rebecca and Xin, C. J. and Yeh, Matthew and Warner, Hana and Guo, Xiangwen and Shams-Ansari, Amirhassan and Barton, David and Sinclair, Neil and Loncar, Marko},
  title   = {{Integrated electro-optics on thin-film lithium niobate}},
  journal = {Nat. Rev. Phys.},
  volume  = {7},
  pages   = {237--254},
  year    = {2025},
  doi     = {10.1038/s42254-025-00825-5}
}

@article{xue2021,
  author  = {Xue, Guang-Tai and Niu, Yun-Fei and Liu, Xiaoyue and Duan, Jia-Chen and Chen, Wenjun and Pan, Ying and Jia, Kunpeng and Wang, Xiaohan and Liu, Hua-Ying and Zhang, Yong and Xu, Ping and Zhao, Gang and Cai, Xinlun and Gong, Yan-Xiao and Hu, Xiaopeng and Xie, Zhenda and Zhu, Shining},
  title   = {{Ultrabright multiplexed energy-time-entangled photon generation from lithium niobate on insulator chip}},
  journal = {Phys. Rev. Appl.},
  volume  = {15},
  pages   = {064059},
  year    = {2021},
  doi     = {10.1103/PhysRevApplied.15.064059}
}

@article{mckenna2022a,
  author  = {McKenna, Timothy P. and Stokowski, Hubert S. and Ansari, Vahid and Mishra, Jatadhari and Jankowski, Marc and Sarabalis, Christopher J. and Herrmann, Jason F. and Langrock, Carsten and Fejer, Martin M. and Safavi-Naeini, Amir H.},
  title   = {{Ultra-low-power second-order nonlinear optics on a chip}},
  journal = {Nat. Commun.},
  volume  = {13},
  pages   = {4532},
  year    = {2022},
  doi     = {10.1038/s41467-022-31134-5}
}

@article{xin2022,
  author  = {Xin, C. J. and Mishra, Jatadhari and Chen, Changchen and Zhu, Di and Shams-Ansari, Amirhassan and Langrock, Carsten and Sinclair, Neil and Wong, Franco N. C. and Fejer, M. M. and Lon{\v{c}}ar, Marko},
  title   = {{Spectrally separable photon-pair generation in dispersion engineered thin-film lithium niobate}},
  journal = {Opt. Lett.},
  volume  = {47},
  pages   = {2830--2833},
  year    = {2022},
  doi     = {10.1364/OL.456873}
}

@article{wang2026a,
  author  = {Wang, Xiaojie and Zhou, Lin and Li, Yue and Mohanraj, Sakthi Sanjeev and Shi, Xiaodong and Yu, Zhuoyang and Yang, Ran and Chen, Xu and Wu, Guangxing and Hao, Hao and Wang, Sihao and Dhyani, Veerendra and Zhu, Di},
  title   = {{On-chip generation of copolarized and spectrally separable photon pairs}},
  journal = {Phys. Rev. Lett.},
  volume  = {136},
  pages   = {253801},
  year    = {2026},
  doi     = {10.1103/cpwf-k58g}
}

@article{kuttner2026,
  author  = {Kuttner, Tristan and Sabatti, Alessandra and Kellner, Jost and Grange, Rachel and Chapman, Robert J.},
  title   = {{Heralded quantum interference in integrated lithium niobate nanophotonics}},
  journal = {Optica Quantum},
  volume  = {4},
  pages   = {121--129},
  year    = {2026},
  doi     = {10.1364/OPTICAQ.578936}
}

@article{jankowski2020,
  author  = {Jankowski, Marc and Langrock, Carsten and Desiatov, Boris and Marandi, Alireza and Wang, Cheng and Zhang, Mian and Phillips, Christopher R. and Lon{\v{c}}ar, Marko and Fejer, M. M.},
  title   = {{Ultrabroadband nonlinear optics in nanophotonic periodically poled lithium niobate waveguides}},
  journal = {Optica},
  volume  = {7},
  pages   = {40--46},
  year    = {2020},
  doi     = {10.1364/OPTICA.7.000040}
}

@article{ekici2025,
  author  = {Ekici, {\c{C}}a{\u{g}}{\i}n and Yu, Yonghe and Adcock, Jeremy C. and Muthali, Alif Laila and Zahidy, Mujtaba and Tan, Heyun and Lin, Zhongjin and Li, Hao and Oxenl{\o}we, Leif K. and Cai, Xinlun and Ding, Yunhong},
  title   = {{Scalable temporal multiplexing of telecom photons via thin-film lithium niobate photonics}},
  journal = {npj Quantum Inf.},
  volume  = {11},
  pages   = {21},
  year    = {2025},
  doi     = {10.1038/s41534-024-00929-3}
}

@article{morrison2022,
  author  = {Morrison, Christopher L. and Graffitti, Francesco and Barrow, Peter and Pickston, Alexander and Ho, Joseph and Fedrizzi, Alessandro},
  title   = {{Frequency-bin entanglement from domain-engineered down-conversion}},
  journal = {APL Photonics},
  volume  = {7},
  pages   = {066102},
  year    = {2022},
  doi     = {10.1063/5.0089313}
}

@article{chen2024,
  author  = {Chen, Pao-Kang and Briggs, Ian and Cui, Chaohan and Zhang, Liang and Shah, Manav and Fan, Linran},
  title   = {{Adapted poling to break the nonlinear efficiency limit in nanophotonic lithium niobate waveguides}},
  journal = {Nat. Nanotechnol.},
  volume  = {19},
  pages   = {44--50},
  year    = {2024},
  doi     = {10.1038/s41565-023-01525-w}
}

@article{franken2026,
  author  = {Franken, C. A. A. and Ghosh, S. S. and Rodrigues, C. C. and Yang, J. and Xin, C. J. and Lu, S. and Witt, D. and Joe, G. and Wiederhecker, G. S. and Boller, K.-J. and Lon{\v{c}}ar, M.},
  title   = {{Milliwatt-level UV generation using sidewall poled lithium niobate}},
  journal = {Nat. Commun.},
  volume  = {17},
  pages   = {3651},
  year    = {2026},
  doi     = {10.1038/s41467-026-68524-y}
}

@article{lindenmann2012,
  author  = {Lindenmann, N. and Balthasar, G. and Hillerkuss, D. and Schmogrow, R. and Jordan, M. and Leuthold, J. and Freude, W. and Koos, C.},
  title   = {{Photonic wire bonding: a novel concept for chip-scale interconnects}},
  journal = {Opt. Express},
  volume  = {20},
  pages   = {17667--17677},
  year    = {2012},
  doi     = {10.1364/OE.20.017667}
}

@article{faleo2026,
  author  = {Faleo, Tommaso and Morrison, Christopher L. and Beignon, Rom{\'e}o and Graffitti, Francesco and Remesh, Vikas and Frick, Stefan and Fedrizzi, Alessandro and Weihs, Gregor and Keil, Robert},
  title   = {{Optimized spectral purity of unfiltered photons via pump and nonlinearity shaping}},
  journal = {Appl. Phys. Lett.},
  volume  = {128},
  pages   = {204004},
  year    = {2026},
  doi     = {10.1063/5.0315044}
}

@article{montaut2017,
  author  = {Montaut, Nicola and Sansoni, Linda and Meyer-Scott, Evan and Ricken, Raimund and Quiring, Viktor and Herrmann, Harald and Silberhorn, Christine},
  title   = {{High-efficiency plug-and-play source of heralded single photons}},
  journal = {Phys. Rev. Appl.},
  volume  = {8},
  pages   = {024021},
  year    = {2017},
  doi     = {10.1103/PhysRevApplied.8.024021}
}

@article{alibart2016,
  author  = {Alibart, Olivier and D'Auria, Virginia and Micheli, Marc De and Doutre, Florent and Kaiser, Florian and Labont{\'e}, Laurent and Lunghi, Tommaso and Picholle, {\'E}ric and Tanzilli, S{\'e}bastien},
  title   = {{Quantum photonics at telecom wavelengths based on lithium niobate waveguides}},
  journal = {J. Opt.},
  volume  = {18},
  pages   = {104001},
  year    = {2016},
  doi     = {10.1088/2040-8978/18/10/104001}
}

@article{dixon2013,
  author  = {Dixon, P. Ben and Shapiro, Jeffrey H. and Wong, Franco N. C.},
  title   = {{Spectral engineering by Gaussian phase-matching for quantum photonics}},
  journal = {Opt. Express},
  volume  = {21},
  pages   = {5879--5890},
  year    = {2013},
  doi     = {10.1364/OE.21.005879}
}

@article{graffitti2018,
  author  = {Graffitti, Francesco and Barrow, Peter and Proietti, Massimiliano and Kundys, Dmytro and Fedrizzi, Alessandro},
  title   = {{Independent high-purity photons created in domain-engineered crystals}},
  journal = {Optica},
  volume  = {5},
  pages   = {514--517},
  year    = {2018},
  doi     = {10.1364/OPTICA.5.000514}
}

@article{takeoka2015,
  author  = {Takeoka, Masahiro and Jin, Rui-Bo and Sasaki, Masahide},
  title   = {{Full analysis of multi-photon pair effects in spontaneous parametric down conversion based photonic quantum information processing}},
  journal = {New J. Phys.},
  volume  = {17},
  pages   = {043030},
  year    = {2015},
  doi     = {10.1088/1367-2630/17/4/043030}
}

@article{houde2025,
  author  = {Houde, Martin and Beaudoin, Liam and Kwolek, Robert and Hirota, Kazuki and Nehra, Rajveer and Quesada, Nicol{\'a}s},
  title   = {{Ultrashort-pulse-pumped, single-mode type-0 squeezers in lithium niobate nanophotonics}},
  journal = {Optica Quantum},
  volume  = {3},
  pages   = {560--568},
  year    = {2025},
  doi     = {10.1364/OPTICAQ.566703}
}

@article{kuzucu2005,
  author  = {Kuzucu, Onur and Fiorentino, Marco and Albota, Marius A. and Wong, Franco N. C. and K{\"a}rtner, Franz X.},
  title   = {{Two-photon coincident-frequency entanglement via extended phase matching}},
  journal = {Phys. Rev. Lett.},
  volume  = {94},
  pages   = {083601},
  year    = {2005},
  doi     = {10.1103/PhysRevLett.94.083601}
}

@article{kaneda2016,
  author  = {Kaneda, Fumihiro and Garay-Palmett, Karina and U'Ren, Alfred B. and Kwiat, Paul G.},
  title   = {{Heralded single-photon source utilizing highly nondegenerate, spectrally factorable spontaneous parametric downconversion}},
  journal = {Opt. Express},
  volume  = {24},
  pages   = {10733--10747},
  year    = {2016},
  doi     = {10.1364/OE.24.010733}
}

@article{christ2009,
  author  = {Christ, A. and Eckstein, A. and Mosley, P. J. and Silberhorn, C.},
  title   = {{Pure single photon generation by type-I PDC with backward-wave amplification}},
  journal = {Opt. Express},
  volume  = {17},
  pages   = {3441--3446},
  year    = {2009},
  doi     = {10.1364/OE.17.003441}
}

@article{luo2020,
  author  = {Luo, Kai-Hong and Ansari, Vahid and Massaro, Marcello and Santandrea, Matteo and Eigner, Christof and Ricken, Raimund and Herrmann, Harald and Silberhorn, Christine},
  title   = {{Counter-propagating photon pair generation in a nonlinear waveguide}},
  journal = {Opt. Express},
  volume  = {28},
  pages   = {3215--3225},
  year    = {2020},
  doi     = {10.1364/OE.378789}
}

@article{liu2021,
  author  = {Liu, Yi-Chen and Guo, Dong-Jie and Ren, Kun-Qian and Yang, Ran and Shang, Minghao and Zhou, Wei and Li, Xinhui and Sun, Chang-Wei and Xu, Ping and Xie, Zhenda and Gong, Yan-Xiao and Zhu, Shi-Ning},
  title   = {{Observation of frequency-uncorrelated photon pairs generated by counter-propagating spontaneous parametric down-conversion}},
  journal = {Sci. Rep.},
  volume  = {11},
  pages   = {12628},
  year    = {2021},
  doi     = {10.1038/s41598-021-92141-y}
}

@article{kellner2026,
  author  = {Kellner, Jost and Sabatti, Alessandra and Kuttner, Tristan and Chapman, Robert J. and Grange, Rachel},
  title   = {{Counter-propagating spontaneous parametric down-conversion source in lithium niobate on insulator}},
  journal = {Optica Quantum},
  volume  = {4},
  pages   = {100--107},
  year    = {2026},
  doi     = {10.1364/OPTICAQ.577154}
}

@article{kaneda2020,
  author  = {Kaneda, Fumihiro and Oikawa, Jo and Yabuno, Masahiro and China, Fumihiro and Miki, Shigehito and Terai, Hirotaka and Mitsumori, Yasuyoshi and Edamatsu, Keiichi},
  title   = {{Spectral characterization of photon-pair sources via classical sum-frequency generation}},
  journal = {Opt. Express},
  volume  = {28},
  pages   = {38993--39004},
  year    = {2020},
  doi     = {10.1364/OE.412448}
}

@article{pickston2021,
  author  = {Pickston, Alexander and Graffitti, Francesco and Barrow, Peter and Morrison, Christopher L. and Ho, Joseph and Bra{\'n}czyk, Agata M. and Fedrizzi, Alessandro},
  title   = {{Optimised domain-engineered crystals for pure telecom photon sources}},
  journal = {Opt. Express},
  volume  = {29},
  pages   = {6991--7002},
  year    = {2021},
  doi     = {10.1364/OE.416843}
}

@article{ma2023,
  author  = {Ma, Zhaohui and Chen, Jia-Yang and Garikapati, Malvika and Li, Zhan and Tang, Chao and Sua, Yong Meng and Huang, Yu-Ping},
  title   = {{Highly efficient and pure few-photon source on chip}},
  journal = {Phys. Rev. Appl.},
  volume  = {20},
  pages   = {044033},
  year    = {2023},
  doi     = {10.1103/PhysRevApplied.20.044033}
}

@article{davis2020,
  author  = {Davis, Alex O. C. and Thiel, Val{\'e}rian and Smith, Brian J.},
  title   = {{Measuring the quantum state of a photon pair entangled in frequency and time}},
  journal = {Optica},
  volume  = {7},
  pages   = {1317--1322},
  year    = {2020},
  doi     = {10.1364/OPTICA.396933}
}

@article{williams2024a,
  author  = {Williams, James and Nehra, Rajveer and Sendonaris, Elina and Ledezma, Luis and Gray, Robert M. and Sekine, Ryoto and Marandi, Alireza},
  title   = {{Ultrashort pulse biphoton source in lithium niobate nanophotonics at 2 \textmu m}},
  journal = {Nanophotonics},
  volume  = {13},
  pages   = {3535--3544},
  year    = {2024},
  doi     = {10.1515/nanoph-2024-0054}
}

@article{christ2011,
  author  = {Christ, Andreas and Laiho, Kaisa and Eckstein, Andreas and Cassemiro, Kati{\'u}scia N. and Silberhorn, Christine},
  title   = {{Probing multimode squeezing with correlation functions}},
  journal = {New J. Phys.},
  volume  = {13},
  pages   = {033027},
  year    = {2011},
  doi     = {10.1088/1367-2630/13/3/033027}
}

@article{hong1987,
  author  = {Hong, C. K. and Ou, Z. Y. and Mandel, L.},
  title   = {{Measurement of subpicosecond time intervals between two photons by interference}},
  journal = {Phys. Rev. Lett.},
  volume  = {59},
  pages   = {2044--2046},
  year    = {1987},
  doi     = {10.1103/PhysRevLett.59.2044}
}

@article{sangeeta2025,
  author  = {{Sangeeta} and Kanseri, Bhaskar},
  title   = {{Scalable, tailored purity heralded single-photon source enabled by second harmonic generation of GHz-rate ultrashort pulsed laser}},
  journal = {APL Quantum},
  volume  = {2},
  pages   = {046114},
  year    = {2025},
  doi     = {10.1063/5.0299102}
}

@article{aboussouan2010,
  author  = {Aboussouan, Pierre and Alibart, Olivier and Ostrowsky, Daniel B. and Baldi, Pascal and Tanzilli, S{\'e}bastien},
  title   = {{High-visibility two-photon interference at a telecom wavelength using picosecond-regime separated sources}},
  journal = {Phys. Rev. A},
  volume  = {81},
  pages   = {021801},
  year    = {2010},
  doi     = {10.1103/PhysRevA.81.021801}
}

@article{samara2021,
  author  = {Samara, Farid and Maring, Nicolas and Martin, Anthony and Raja, Arslan S and Kippenberg, Tobias J and Zbinden, Hugo and Thew, Rob},
  title   = {{Entanglement swapping between independent and asynchronous integrated photon-pair sources}},
  journal = {Quantum Sci. Technol.},
  volume  = {6},
  pages   = {045024},
  year    = {2021},
  doi     = {10.1088/2058-9565/abf599}
}

@article{finco2024,
  author  = {Finco, Giovanni and Miserocchi, Filippo and Maeder, Andreas and Kellner, Jost and Sabatti, Alessandra and Chapman, Robert J. and Grange, Rachel},
  title   = {{Time-bin entangled Bell state generation and tomography on thin-film lithium niobate}},
  journal = {npj Quantum Inf.},
  volume  = {10},
  pages   = {135},
  year    = {2024},
  doi     = {10.1038/s41534-024-00925-7}
}

@article{shapiro2025,
  author  = {Shapiro, Jeffrey H. and Embleton, Clark and Raymer, Michael G. and Smith, Brian J.},
  title   = {{High-fidelity quasideterministic entanglement generation using phase-matched spectral islands in a zero-added-loss multiplexing architecture}},
  journal = {Phys. Rev. A},
  volume  = {112},
  pages   = {062616},
  year    = {2025},
  doi     = {10.1103/ykvm-17wh}
}

@misc{tsujimoto2026,
  author       = {Tsujimoto, Yoshiaki and Ichii, Daiki and Ikuta, Rikizo and Fujiwara, Mikio and Takeoka, Masahiro and Kato, Go and Wakui, Kentaro},
  title        = {{Experimental zero-added-loss multiplexing Bell-pair source for long-haul quantum networks}},
  howpublished = {Preprint at \url{https://doi.org/10.48550/arXiv.2608.18666}},
  year         = {2026}
}

@article{sinclair2014,
  author  = {Sinclair, Neil and Saglamyurek, Erhan and Mallahzadeh, Hassan and Slater, Joshua A. and George, Mathew and Ricken, Raimund and Hedges, Morgan P. and Oblak, Daniel and Simon, Christoph and Sohler, Wolfgang and Tittel, Wolfgang},
  title   = {{Spectral multiplexing for scalable quantum photonics using an atomic frequency comb quantum memory and feed-forward control}},
  journal = {Phys. Rev. Lett.},
  volume  = {113},
  pages   = {053603},
  year    = {2014},
  doi     = {10.1103/PhysRevLett.113.053603}
}

@article{krovi2016,
  author  = {Krovi, Hari and Guha, Saikat and Dutton, Zachary and Slater, Joshua A. and Simon, Christoph and Tittel, Wolfgang},
  title   = {{Practical quantum repeaters with parametric down-conversion sources}},
  journal = {Appl. Phys. B},
  volume  = {122},
  pages   = {52},
  year    = {2016},
  doi     = {10.1007/s00340-015-6297-4}
}

@article{giustina2015,
  author  = {Giustina, Marissa and Versteegh, Marijn A. M. and Wengerowsky, S{\"o}ren and Handsteiner, Johannes and Hochrainer, Armin and Phelan, Kevin and Steinlechner, Fabian and Kofler, Johannes and Larsson, Jan-{\AA}ke and Abell{\'a}n, Carlos and Amaya, Waldimar and Pruneri, Valerio and Mitchell, Morgan W. and Beyer, J{\"o}rn and Gerrits, Thomas and Lita, Adriana E. and Shalm, Lynden K. and Nam, Sae Woo and Scheidl, Thomas and Ursin, Rupert and Wittmann, Bernhard and Zeilinger, Anton},
  title   = {{Significant-loophole-free test of Bell's theorem with entangled photons}},
  journal = {Phys. Rev. Lett.},
  volume  = {115},
  pages   = {250401},
  year    = {2015},
  doi     = {10.1103/PhysRevLett.115.250401}
}

@article{rusing2019,
  author  = {R{\"u}sing, M. and Zhao, J. and Mookherjea, S.},
  title   = {{Second harmonic microscopy of poled x-cut thin film lithium niobate: Understanding the contrast mechanism}},
  journal = {J. Appl. Phys.},
  volume  = {126},
  pages   = {114105},
  year    = {2019},
  doi     = {10.1063/1.5113727}
}

@article{franken2025,
  author  = {Franken, Cornelis A. A. and Cheng, Rebecca and Powell, Keith and Kyriazidis, Georgios and Rosborough, Victoria and Musolf, Juergen and Shah, Maximilian and Barton, III, David R. and Hills, Gage and Johansson, Leif and Boller, Klaus-J. and Lon{\v{c}}ar, Marko},
  title   = {{High-power and narrow-linewidth laser on thin-film lithium niobate enabled by photonic wire bonding}},
  journal = {APL Photonics},
  volume  = {10},
  pages   = {026107},
  year    = {2025},
  doi     = {10.1063/5.0231827}
}

@article{tambasco2016,
  author  = {Tambasco, J.-L. and Boes, A. and Helt, L. G. and Steel, M. J. and Mitchell, A.},
  title   = {{Domain engineering algorithm for practical and effective photon sources}},
  journal = {Opt. Express},
  volume  = {24},
  pages   = {19616--19626},
  year    = {2016},
  doi     = {10.1364/OE.24.019616}
}

@article{graffitti2017,
  author  = {Graffitti, Francesco and Kundys, Dmytro and Reid, Derryck T. and Bra{\'n}czyk, Agata M. and Fedrizzi, Alessandro},
  title   = {{Pure down-conversion photons through sub-coherence-length domain engineering}},
  journal = {Quantum Sci. Technol.},
  volume  = {2},
  pages   = {035001},
  year    = {2017},
  doi     = {10.1088/2058-9565/aa78d4}
}

@article{fejer1992,
  author  = {Fejer, M. M. and Magel, G. A. and Jundt, D. H. and Byer, R. L.},
  title   = {{Quasi-phase-matched second harmonic generation: tuning and tolerances}},
  journal = {IEEE J. Quantum Electron.},
  volume  = {28},
  pages   = {2631--2654},
  year    = {1992},
  doi     = {10.1109/3.161322}
}

@article{weiner2000,
  author  = {Weiner, A. M.},
  title   = {{Femtosecond pulse shaping using spatial light modulators}},
  journal = {Rev. Sci. Instrum.},
  volume  = {71},
  pages   = {1929--1960},
  year    = {2000},
  doi     = {10.1063/1.1150614}
}

@article{avenhaus2009,
  author  = {Avenhaus, Malte and Eckstein, Andreas and Mosley, Peter J. and Silberhorn, Christine},
  title   = {{Fiber-assisted single-photon spectrograph}},
  journal = {Opt. Lett.},
  volume  = {34},
  pages   = {2873--2875},
  year    = {2009},
  doi     = {10.1364/OL.34.002873}
}

@article{law2000,
  author  = {Law, C. K. and Walmsley, I. A. and Eberly, J. H.},
  title   = {{Continuous frequency entanglement: effective finite Hilbert space and entropy control}},
  journal = {Phys. Rev. Lett.},
  volume  = {84},
  pages   = {5304--5307},
  year    = {2000},
  doi     = {10.1103/PhysRevLett.84.5304}
}

@article{klyshko1980,
  author  = {Klyshko, D. N.},
  title   = {{Use of two-photon light for absolute calibration of photoelectric detectors}},
  journal = {Sov. J. Quantum Electron.},
  volume  = {10},
  pages   = {1112--1117},
  year    = {1980},
  doi     = {10.1070/QE1980v010n09ABEH010660}
}

@article{sekatski2012,
  author  = {Sekatski, P and Sangouard, N and Bussi{\`e}res, F and Clausen, C and Gisin, N and Zbinden, H},
  title   = {{Detector imperfections in photon-pair source characterization}},
  journal = {J. Phys. B At. Mol. Opt. Phys.},
  volume  = {45},
  pages   = {124016},
  year    = {2012},
  doi     = {10.1088/0953-4075/45/12/124016}
}

@article{sempere-llagostera2022,
  author  = {Sempere-Llagostera, S. and Thekkadath, G. S. and Patel, R. B. and Kolthammer, W. S. and Walmsley, I. A.},
  title   = {{Reducing g$^{(2)}$(0) of a parametric down-conversion source via photon-number resolution with superconducting nanowire detectors}},
  journal = {Opt. Express},
  volume  = {30},
  pages   = {3138--3147},
  year    = {2022},
  doi     = {10.1364/OE.450172}
}

@article{chen2021,
  author  = {Chen, Zhaoxi and Yang, Jingwei and Wong, Wing-Han and Pun, Edwin Yue-Bun and Wang, Cheng},
  title   = {{Broadband adiabatic polarization rotator-splitter based on a lithium niobate on insulator platform}},
  journal = {Photonics Res.},
  volume  = {9},
  pages   = {2319--2324},
  year    = {2021},
  doi     = {10.1364/PRJ.432906}
}

\section{Acknowledgements}

We thank Prof. Young-Ik Sohn, Prof. Christine Silberhorn, Prof. Chaohan Cui and Dr. Silia Babel for discussions.
We thank Prof. Eric Mazur and Dr. Norman Lippok for lending equipment.
We thank the Superconducting Materials \& Devices group at the Jet Propulsion Laboratory for providing superconducting nanowire single-photon detectors.
Device fabrication was performed in part at the Harvard University Center for Nanoscale Systems (CNS).

\section{Funding}

This work was supported by the National Science Foundation (NSF) Engineering Research Center for Quantum Networks (EEC-1941583); NSF QuIC-TAQS (OMA-2138068); NSF MRI (2320265); the Defense Advanced Research Projects Agency (HR0011-26-9-E125, HR0011-26-9-E119, HR0011-24-2-0360); National Research Foundation of Korea (NRF-2022M3K4A1094782); AWS Center for Quantum Networking's research alliance with the Harvard Quantum Initiative (Grant Nos. A50791 and A60290); NASA (80NSSC22K0262, 80NSSC23PB442); IonQ Inc.; A*STAR National Science Scholarship; Harvard Quantum Initiative.
L.S.M. acknowledges CAPES-Fulbright and Behring Foundation fellowships.
A.C. acknowledges a Rubicon postdoctoral fellowship from the Dutch Research Council (019.231EN.011) and the Gordon and Betty Moore Foundation.

\section{Author contributions}

J.Y., C.J.X., M.G.R., B.J.S., N.S., and M.L. conceived the project.
J.Y. designed and fabricated the devices, performed the measurements, and analyzed the data with assistance from C.J.X. T.G. helped design the polarization beam splitter-rotator and measure its performance.
D.W., S.L., L.S.M., X.Z. and A.S.-A. assisted with device fabrication.
D.W. also contributed to device packaging.
N.T. and A.M. helped build the 4f pulse shaper.
S.L. and A.C. assisted with the classical measurements, and M.Y., N.T., C.J., and Y.S. assisted with the quantum measurements.
The poling design concept and JSI characterization were discussed with J.H.L. and M.G.R. B.J.S., N.S., and M.L. supervised the project.
J.Y. wrote the manuscript with substantial contributions from C.J.X., S.L., N.S. and M.L., with input from all authors.

\section{Competing interests}

Marko Lončar (M.L.) and C.J. Xin (C.J.X.) are involved in developing thin-film lithium niobate technologies at HyperLight Corporation.
Amirhassan Shams-Ansari (A.S.-A.) is involved in building quantum light engines at Monarch Quantum.
The remaining authors declare no competing interests.

\section{Additional information}

Supplementary Information is available for this paper. Correspondence and requests for materials should be addressed to Jiayu Yang or Marko Lončar.

\clearpage

\section{Extended Data Figures}

\setcounter{figure}{0}
\renewcommand{\figurename}{Extended Data Fig.}
\renewcommand{\theHfigure}{ED\arabic{figure}}

\begin{figure}[!htbp]
\centering
\includegraphics[width=\textwidth]{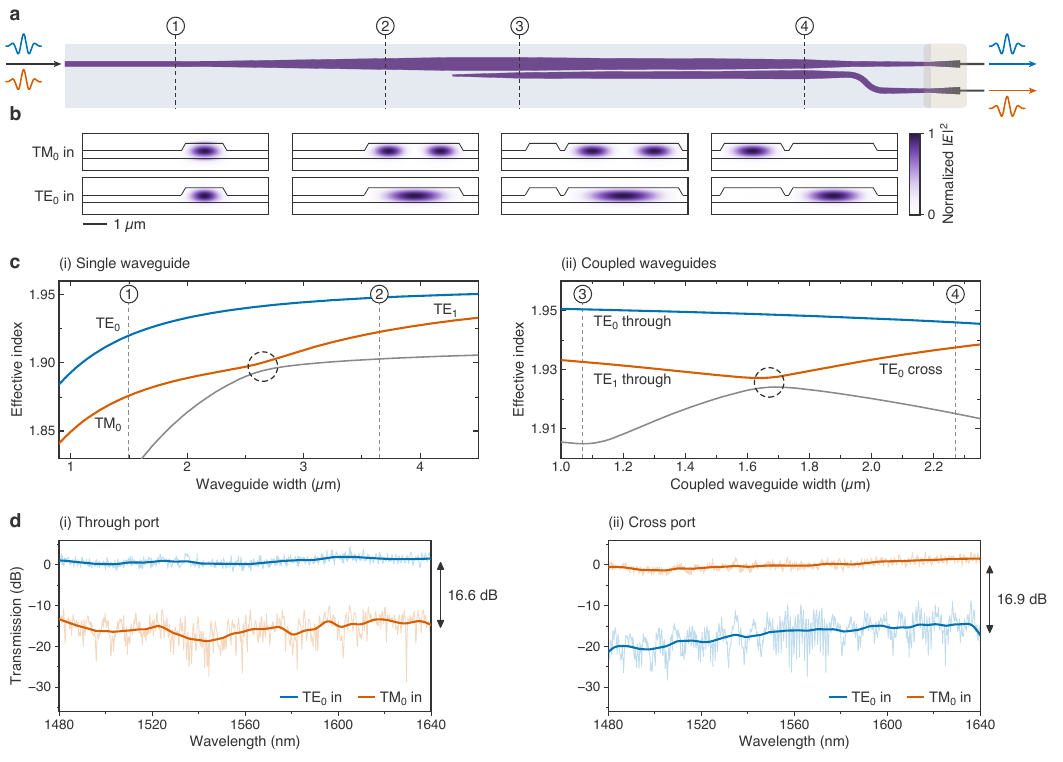}
\caption{\textbf{Design and characterization of the adiabatic polarization beam splitter-rotator.} \textbf{a}, Schematic of the polarization beam splitter-rotator (PBSR)\cite{chen2021}.
A single-waveguide taper converts TM$_0$ into TE$_1$ (\ding{172}--\ding{173}), and an asymmetric adiabatic coupler then transfers TE$_1$ into TE$_0$ of the cross waveguide (\ding{174}--\ding{175}), while TE$_0$ stays in the through waveguide.
\textbf{b}, Simulated mode profiles at cross-sections \ding{172}--\ding{175} for TM$_0$ (top) and TE$_0$ (bottom) input.
\textbf{c}, Simulated effective indices versus width at 1550 nm for (i) the single waveguide and (ii) the coupled waveguides.
Blue and orange curves trace the modes carrying the TE$_0$ and TM$_0$ inputs; dashed circles mark the TM$_0$--TE$_1$ hybridization and the TE$_1$--TE$_0$ anticrossing.
\textbf{d}, Measured transmission at the (i) through and (ii) cross ports for TE$_0$ (blue) and TM$_0$ (orange) input, normalized to a straight waveguide.
Faint lines are raw data; solid lines are Gaussian-smoothed ($\sigma=3$ nm).
Arrows indicate mean extinction ratios of 16.6 dB and 16.9 dB over 1480--1640 nm.}
\label{fig:ed1}
\end{figure}

\begin{figure}[!htbp]
\centering
\includegraphics[width=0.406\textwidth]{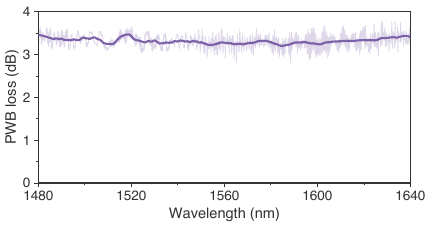}
\caption{\textbf{Loss spectrum of the photonic wire bonds.} Measured loss per bond of the photonic wire bonds (PWBs).
The faint line is raw data; the solid line is smoothed (Savitzky-Golay filter with 12 nm window).
The mean loss is 3.3 dB per link over 1480--1640 nm.}
\label{fig:ed2}
\end{figure}

\begin{figure}[!htbp]
\centering
\includegraphics[width=\textwidth]{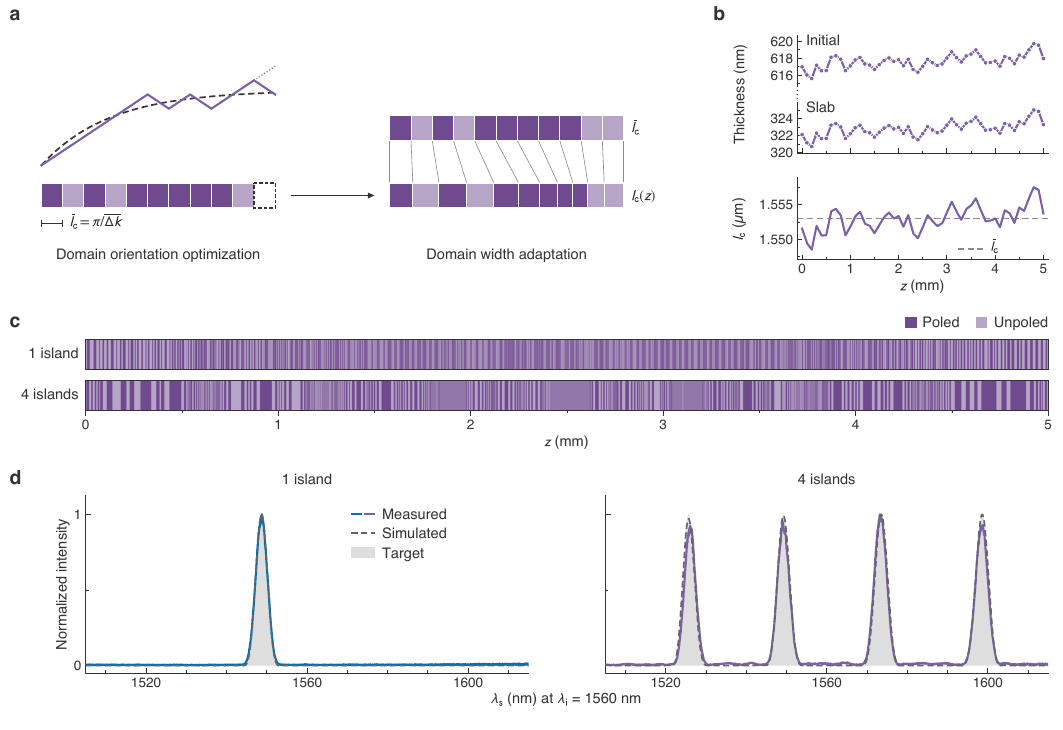}
\caption{\textbf{Two-stage poling design for multi-island phase matching.} \textbf{a}, Schematic of the custom poling algorithm: domain orientations are optimized on a uniform grid with domain length $\bar{l}_c=\pi/\overline{\Delta k}$, and the domain widths are then adapted to the local coherence length $l_c(z)$.
\textbf{b}, Initial film and slab thickness (top) and local coherence length $l_c$ (bottom) along the four-island device.
The dashed line marks $\bar{l}_c$.
\textbf{c}, Layout of poled (dark) and unpoled (light) domains of the one- and four-island designs along the 5 mm waveguide.
\textbf{d}, Measured SFG spectra of the one- and four-island devices at $\lambda_i=1560$ nm (solid, the same data as Fig. 2c), with the simulated phase-matching function of the optimized poling design (dashed) and the Gaussian target function (grey).
The optimization and the experiment results match the target function well.}
\label{fig:ed3}
\end{figure}

\begin{figure}[!htbp]
\centering
\includegraphics[width=\textwidth]{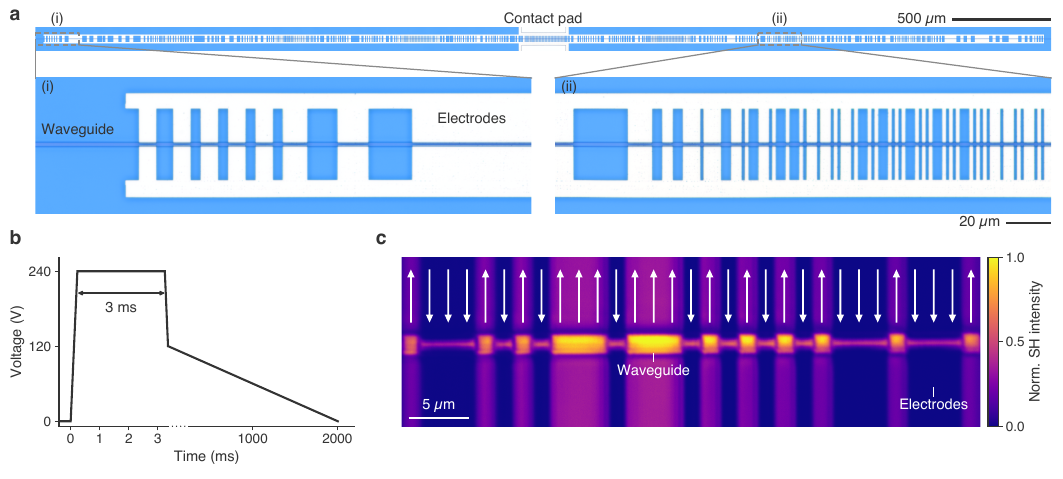}
\caption{\textbf{Gaussian poling of the thin-film lithium niobate waveguides.} \textbf{a}, Microscope image of a 5-mm-long sidewall poling electrode along a waveguide, with zoomed-in views of (i) the start of the electrode and (ii) a section approximately 3.61 mm from the start of the electrode.
\textbf{b}, Poling voltage waveform: 240 V is held for 3 ms, then drops to 120 V and is finally linearly ramped down to 0 V, 2 s in total.
\textbf{c}, Confocal second-harmonic imaging of a poled waveguide with sidewall poling electrodes.
Arrows indicate the domain orientation of each coherence length.}
\label{fig:ed4}
\end{figure}

\begin{figure}[!htbp]
\centering
\includegraphics[width=\textwidth]{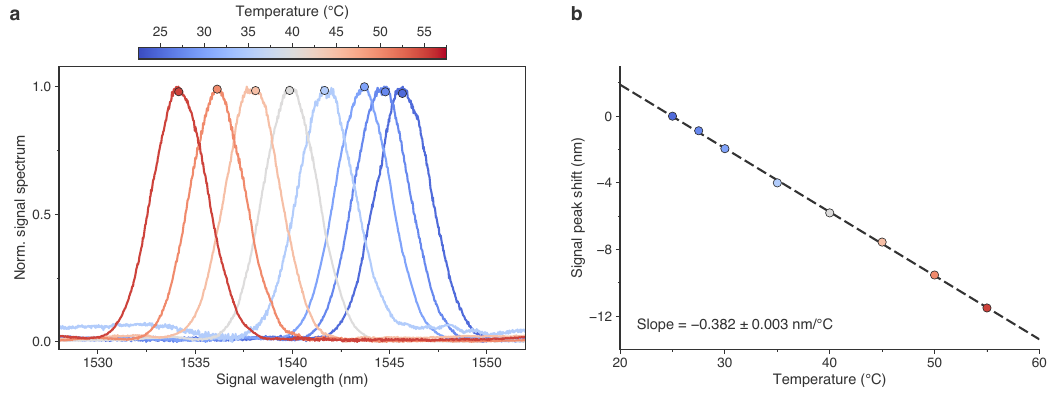}
\caption{\textbf{Thermal tuning of sum-frequency generation.} \textbf{a}, Signal spectrum obtained from measured PMF with sum-frequency generation at different temperatures.
\textbf{b}, Linear fit of the signal peak wavelength shift as a function of temperature, which gives a signal-wavelength thermal tuning coefficient of $-$0.382 nm \textdegree C$^{-1}$.
The color corresponds to the color bar in a.}
\label{fig:ed5}
\end{figure}

\begin{figure}[!htbp]
\centering
\includegraphics[width=0.831\textwidth]{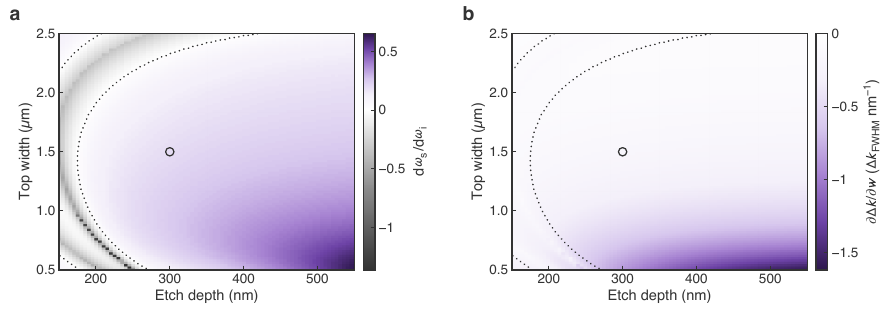}
\caption{\textbf{Waveguide geometry design for type-II phase matching.} \textbf{a}, Simulated inverse slope of the phase-matching function, $d\omega_s/d\omega_i$, versus etch depth and top width for a 780 nm TM$_0$ pump, a 1560 nm TE$_0$ signal and a 1560 nm TM$_0$ idler, with 600 nm initial film thickness and 60\textdegree{} sidewall angle.
\textbf{b}, Simulated sensitivity of the phase mismatch to the top width, $\partial\Delta k/\partial w$, normalized to the FWHM of the sinc$^2$ phase-matching function of a 5-mm-long periodically poled waveguide.
Dotted lines indicate $d\omega_s/d\omega_i=0$, where the slope changes sign.
Circles indicate the device geometry considered in our work (300 nm etch depth, 1.5 \textmu m top width), where the slope is positive ($d\omega_i/d\omega_s=5.2$) and the sensitivity (1 FWHM shift/5.4 nm) is acceptable based on the top width error in fabrication.}
\label{fig:ed6}
\end{figure}

\begin{figure}[!htbp]
\centering
\includegraphics[width=0.833\textwidth]{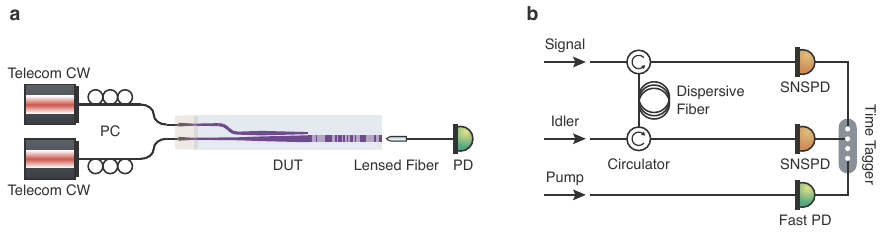}
\caption{\textbf{Setups for spectrum characterization.} \textbf{a}, Sum-frequency generation measurement setup for PMF characterization.
\textbf{b}, Time-of-flight measurement setup for JSI characterization.
CW: continuous wave; PC: polarization controller; DUT: device under test; PD: photodiode; SNSPD: superconducting nanowire single-photon detector.}
\label{fig:ed7}
\end{figure}

\begin{figure}[!htbp]
\centering
\includegraphics[width=\textwidth]{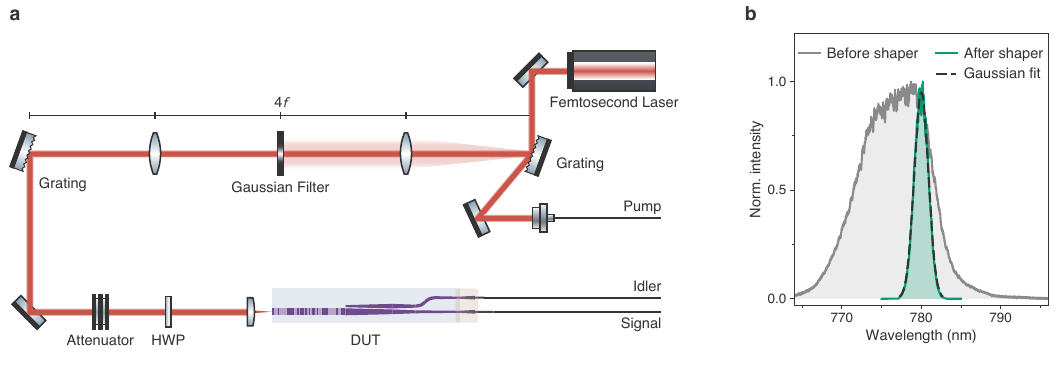}
\caption{\textbf{Spectral shaping of input pulsed pump for SPDC measurement.} \textbf{a}, Setup schematic for the input pump pulse shaping.
HWP: half-wave plate; DUT: device under test.
\textbf{b}, Measured pump spectrum before (grey) and after (teal) the pulse shaper.
The dashed line is a Gaussian fit of the filtered spectrum with $R^2=0.997$.}
\label{fig:ed8}
\end{figure}

\end{document}